\documentclass[letterpaper,twocolumn,10pt]{article}
\usepackage{usenix}

\usepackage{amsmath,amssymb}
\usepackage{microtype}
\usepackage{graphicx}
\usepackage{booktabs}
\usepackage{multirow}
\usepackage{enumitem}
\setlist[itemize]{leftmargin=1.1em,nosep,topsep=2pt plus 1pt minus 1pt,itemsep=1.5pt plus 1pt minus 1pt}
\usepackage{titlesec}
\titleformat{\section}{\normalfont\large\bfseries}{\thesection}{1em}{}
\titleformat{\subsection}{\normalfont\large\bfseries}{\thesubsection}{1em}{}
\titlespacing*{\section}{0pt}{7pt plus 1pt minus 1pt}{3.5pt plus 0.5pt minus 0.5pt}
\titlespacing*{\subsection}{0pt}{6pt plus 1pt minus 1pt}{3pt plus 0.5pt minus 0.5pt}
\usepackage{tabularx}
\usepackage{makecell}
\usepackage[nointegrals]{wasysym}

\newcommand{\full}{\CIRCLE}
\newcommand{\half}{\LEFTcircle}
\newcommand{\none}{\Circle}

\newcommand{\sys}{\mbox{Loghub-3.0}}
\newcommand{\papertitle}{\sys{}: A Large-Scale SWE-Aligned%
  \texorpdfstring{\\}{ }Observability Benchmark for Agentic Cloud Systems}
\hypersetup{
  pdftitle={\papertitle},
  pdfauthor={Shihao Weng, Jiongchi Yu, Yang Feng, Jinyang Liu, Zhihan Jiang,
    Xinfeng Li, Yang Liu, Michael R. Lyu}
}

\newcommand{\authorentry}[3]{%
  \parbox[t]{.25\textwidth}{\centering
    {\large #1\textsuperscript{#2}\par}
    {\small\ttfamily\hypersetup{urlcolor=blue!40!black}\href{mailto:#3}{#3}\par}}}

\newcommand{\projectheader}{%
  \vbox to 0pt{%
    \vss
    \hbox to \textwidth{%
      \href{https://logpai.com/}{\includegraphics[height=17.5pt]{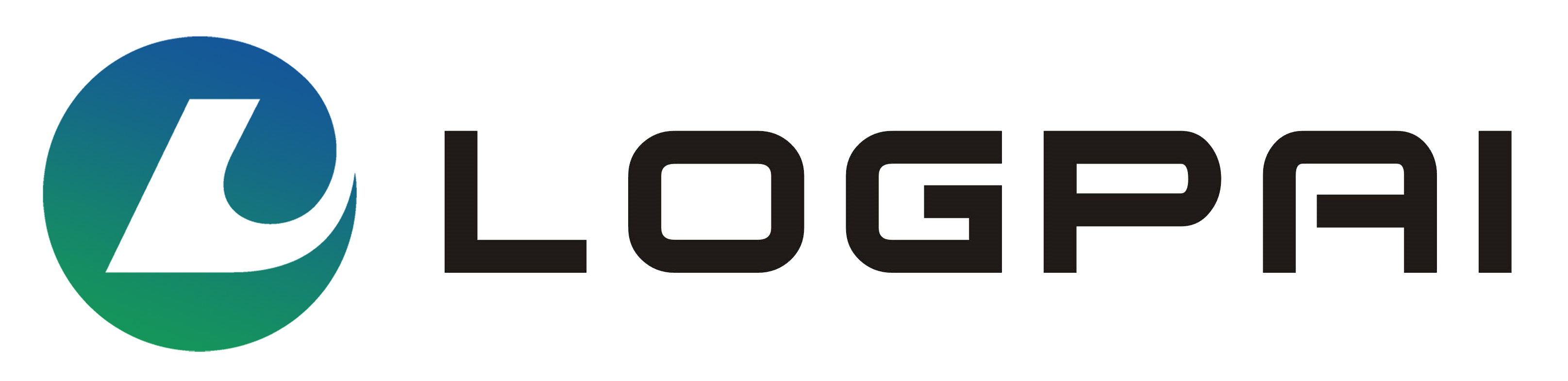}}\hfil}%
    \vskip 4pt
    {\color{black!42}\hrule height .4pt}%
    \vskip 15pt}%
  \nointerlineskip}

\newcommand{\repourl}{https://github.com/logpai/loghub-3.0}
\newcommand{\repolink}{%
  \begingroup
  \hypersetup{urlcolor=blue!40!black}%
  \href{\repourl}{%
    \raisebox{-.18em}{\includegraphics[height=1em]{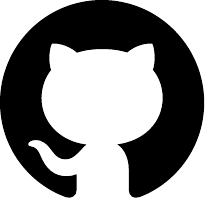}}%
    \hspace{4pt}\texttt{\repourl}}%
  \endgroup}

\newcommand{\finding}[2]{%
  \vspace{2pt}\noindent%
  \fcolorbox{gray!50}{gray!8}{%
    \parbox{\dimexpr\linewidth-2\fboxsep-2\fboxrule\relax}{%
      \textbf{Finding #1:} #2%
    }%
  }\vspace{2pt}%
}

\newtheorem{observation}{Observation}
\AtBeginDocument{%
  \setlength{\abovedisplayskip}{4pt plus 1pt minus 1pt}%
  \setlength{\belowdisplayskip}{4pt plus 1pt minus 1pt}%
  \setlength{\abovedisplayshortskip}{2.5pt plus 1pt minus 1pt}%
  \setlength{\belowdisplayshortskip}{2.5pt plus 1pt minus 1pt}%
}

\graphicspath{{figures/}}

\begin{document}

\date{}

\title{\projectheader\Large\bfseries \papertitle}

\author{%
  \begin{tabular}{@{}c@{}c@{}c@{}c@{}}
    \authorentry{Shihao Weng}{1}{shweng@smail.nju.edu.cn} &
    \authorentry{Jiongchi Yu}{2}{jiongchiyu@acm.org} &
    \authorentry{Yang Feng}{1,\hyperlink{corresponding}{\textcolor{black}{*}}}{fengyang@nju.edu.cn} &
    \authorentry{Jinyang Liu}{3}{liujy725@gmail.com} \\
    \noalign{\vskip 5pt}
    \authorentry{Zhihan Jiang}{3}{zhjiang22@gmail.com} &
    \authorentry{Xinfeng Li}{4}{lxfmakeit@gmail.com} &
    \authorentry{Yang Liu}{2}{yangliu@ntu.edu.sg} &
    \authorentry{Michael R. Lyu}{3}{lyu@cse.cuhk.edu.hk}
  \end{tabular}\\[7pt]
  \textsuperscript{1}\,State Key Laboratory for Novel Software Technology, Nanjing University\qquad
  \textsuperscript{2}\,Nanyang Technological University\\
  \textsuperscript{3}\,The Chinese University of Hong Kong\qquad
  \textsuperscript{4}\,The Hong Kong Polytechnic University\\[9pt]
  \repolink\vspace{7pt}
}

\maketitle
\begingroup
  \renewcommand{\thefootnote}{*}
  \footnotetext[1]{\hypertarget{corresponding}{Corresponding author.}}
\endgroup

\begin{abstract}
Cloud observability and AIOps pipelines are often evaluated on loud faults
such as crashes, resource spikes, and packet drops. In agentic cloud systems,
services can accept well-formed but unauthorized requests while containers
stay healthy and resource usage remains flat. We present \sys{}, an
observability benchmark that links runtime telemetry to real software defects
and the source revisions deployed before and after each fix. We reproduce
40 vulnerabilities across 410 runs on Atrium, an enterprise cloud platform
integrating 27 unmodified open-source products. Running the same request on
vulnerable and patched deployments lets us distinguish successful exploits
from blocked attempts.
Our monitoring pipeline detects 76.7\% of injected faults (96.7\% per
service). Across 19 AIOps and security detectors, the best detection rate
drops from 60.8\% for attacks versus benign traffic to 6.7\% for successful
versus blocked attacks. Fusing logs, metrics, packets, execution traces,
and security rules catches only 9 of 40 CVEs (1 of 16 quiet CVEs on consecutive
patches), and 12 unmodified root-cause analysis methods achieve zero lift over
blocked-run topology bias. Conventional telemetry records request syntax and
resource impact while omitting security decisions, and 30 of 40 CVEs lack a
check to log. Checking extracted action context externally against intended
policy separates 12 of 30 quiet CVEs at zero false positives and transfers
unchanged to all 3 wire-visible CVEs across 7 unseen AI products, motivating
resource-sink spans for decision-plane observability.
\end{abstract}

\section{Introduction}
\label{sec:intro}

Enterprise clouds increasingly deploy LLM workspaces, workflow builders, and
agent frameworks alongside API gateways, identity providers, databases, message
brokers, and search clusters. In these \emph{agentic cloud systems}, agents
invoke tools on behalf of users while cloud services manage credentials and
enforce tenant boundaries. Operators rely on
automated observability pipelines~\cite{dapper}, spanning log and metric
detectors, network IDS and WAF engines, and root-cause analysis (RCA), to flag
failures in flight and localize the compromised service.

\begin{figure*}[t]
  \centering
  \includegraphics[width=\textwidth,trim=1bp 2bp 14bp 2bp,clip]{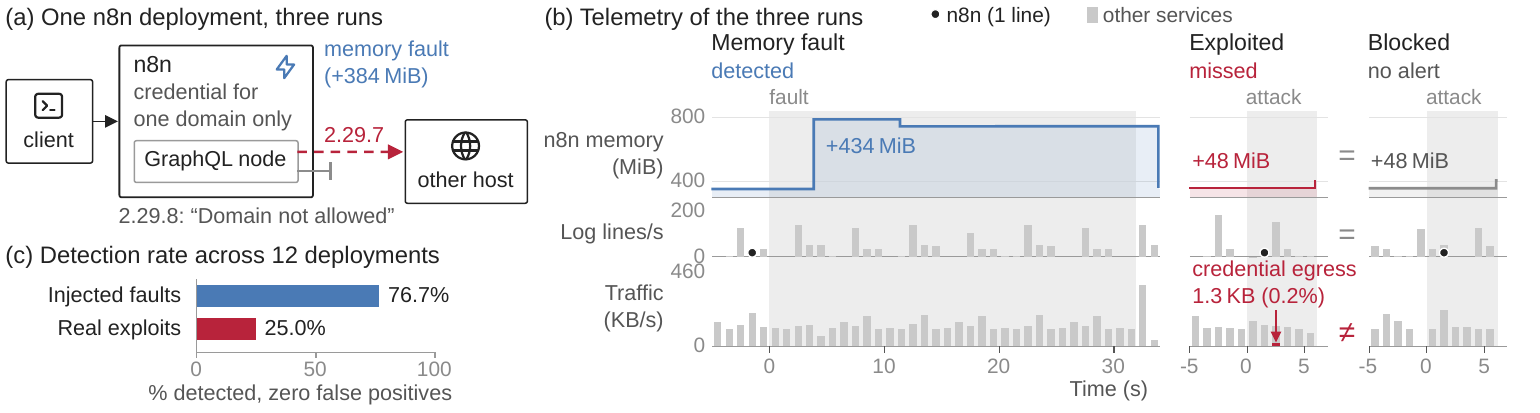}
  \caption{\textbf{An injected fault is loud; a real exploit on the same deployment is
  quiet.} (a)~One n8n deployment, run three times. (b)~Telemetry of the three runs on a
  common time scale. (c)~Detection at zero false positives across 12 deployments.}
  \label{fig:teaser}
\end{figure*}

These pipelines are built and benchmarked on loud faults injected into
microservice testbeds~\cite{aiopslab,rcaeval,deathstarbench,itbench}: CPU hogs,
memory leaks, killed containers, and dropped packets that deform resource
curves and flood error logs. Security failures in cloud AI stacks behave
differently (Figure~\ref{fig:teaser}). In n8n~2.29.7, a GraphQL node forwards a
domain-restricted credential to an arbitrary host (GHSA-gq66-9cw5-j5jm).
Because the exploit runs as a valid workflow that the server permits, container
memory ($+48$\,MiB) and n8n logs (one line) match the patched 2.29.8 run that
refuses it. Only 1.3\,KB of outbound credential traffic differs (0.2\% of
attack-window bytes). The detector that catches a 384\,MiB memory fault
($+434$\,MiB peak) on this deployment misses every exploit round.

Testing whether this blind spot is systematic requires four properties that no
prior benchmark combines (Table~\ref{tab:landscape}): real interface-triggered
CVEs in an AI stack, full operator telemetry, exact behavioral labels, and a
\emph{blocked-attack control} sending the identical attack to the patched
service. Production clouds face constant probing where most attempts
fail~\cite{nodoze}. Without a blocked-attack control, matching attack syntax
looks like verifying compromises~\cite{kruegel-dimva04,sommer-sp10}, and blaming
central hubs looks like root-cause localization. Current AIOps suites inject
resource faults~\cite{aiopslab,rcaeval,itbench}, IDS corpora label attack
traffic~\cite{cicids}, and offensive AI benchmarks grade exploit generation
without capturing target observability~\cite{cvebench,cybench,bountybench}.

We build \emph{Atrium}, an enterprise platform integrating 13 open-source
LLM applications and agent frameworks with 14 infrastructure services through
four custom services. Our benchmark, \emph{\sys{}}, reproduces 40 real
vulnerabilities across all 27 products and 24 CWE classes. We run the same
proof of concept (PoC) on two isolated copies that differ only in the target
product's version and automatically verify both~outcomes.

We align telemetry with software engineering (SWE) artifacts by linking each
run in a pair to the upstream defect record and the deployed source revision,
identified by a Git commit or source archive digest. Across 410 vulnerability
runs and 288 fault-control runs, \sys{} contains 7.8 million log lines
alongside metrics, network captures, and execution traces. We separately
isolate the effects of individual fixes in 24 additional
runs (Section~\ref{sec:fusion}).

\begin{figure*}[t]
  \centering
  \includegraphics[width=\textwidth]{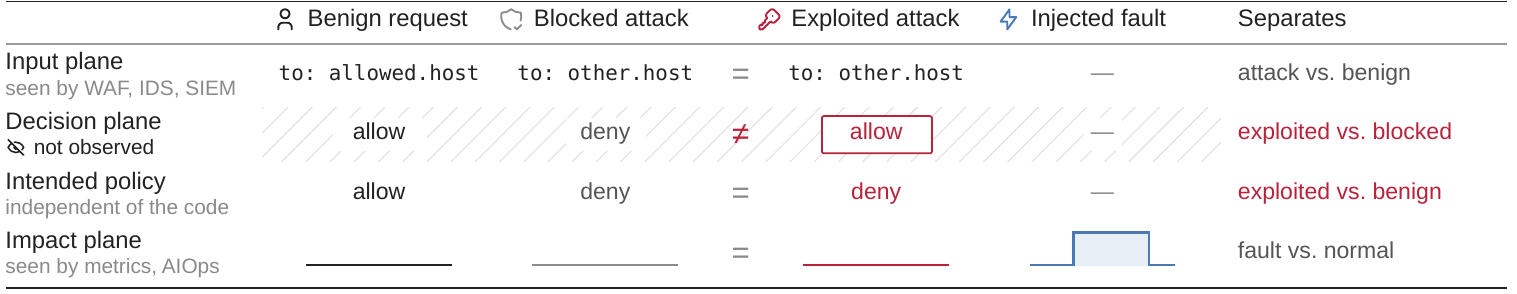}
  \caption{\textbf{Three planes of a request and its intended policy.} The decision
  separates exploited from blocked attacks, and intended policy separates exploits from
  benign requests. No deployed detector observes the decision (hatched).}
  \label{fig:planes}
\end{figure*}

Evaluating cloud observability end-to-end on \sys{} reveals a fundamental gap:
\emph{conventional telemetry records request syntax and physical impact while
omitting security decisions} (Figure~\ref{fig:planes}). Because 30 of our 40
CVEs lack a check or bound in the vulnerable code, internal check-site logging
has no decision to record. This blind spot induces outcome symmetry at every
stage:

\begin{itemize}
\item \textbf{Evidence exists across copies yet fades in seconds.} All 40 CVEs
  leave cross-copy deltas, yet single-copy zero-FP catches 8, trigger-new log
  templates vanish within 10\,s, and LLM apps are 3.3$\times$ quieter than
  infra.
\item \textbf{Attack matching masks outcome blindness.} Across 19 detectors,
  zero-FP detection drops from up to 60.8\% against benign traffic to
  $\le 2.5\%$ against blocked attacks for all request and log monitors (at most
  6.7\% overall via memory growth), as patched servers log louder refusals than
  silent exploits.
\item \textbf{Multi-source fusion, traces, and raw ML stall.} Fusing all
  sources and security rules catches 9 of 40 CVEs, and only 1 of 16 quiet CVEs
  on consecutive patches after surgical patch isolation removes release drift.
  Raw traces and cross-CVE supervised models fail to generalize.
\item \textbf{Policy semantics unlock wire exploits and expose hook fragility.}
  Adding intended policy $P^\ast(c)$ lifts supervised ML from 0 to 8 of 12
  unseen quiet CVEs (12 of 12 live). Our 860\,LOC external monitor separates 12
  of 30 quiet CVEs at zero FP and transfers unchanged to all 3 wire CVEs across
  7 unseen AI products, whereas Python hooks miss all 4 local CVEs.
\item \textbf{RCA follows topology priors and decoys.} All 12 unmodified RCA
  methods yield zero positive lift over blocked-run bias, and benign restarts
  hijack 70.0\% of graph picks under live load. Curating agent inputs yields
  $+11.7$\,pp lift ($+17.3$\,pp consecutive patches, $+20.0$\,pp live), beating
  larger models and syntax alerts.
\item \textbf{Loud faults remain easy on the same stacks.} The same pipeline
  catches 76.7\% of injected faults (96.7\% per service) vs.\ 25.0\% of real
  CVEs on 12 stacks, with $+25.0$ to $+50.0$\,pp RCA lift.
\end{itemize}

\textbf{Contributions.} We contribute: (1)~Atrium and \sys{}, a 27-product
cloud AI stack and 40-CVE counterfactual benchmark with patch-aligned ground
truth, blocked-attack controls, and surgical minimal-patch isolation; (2)~an
evaluation of 19 detectors, outcome-aware ML baselines, 12 RCA methods, and 288
fault controls separating attack detection from compromise verification and
exposing RCA priors; and (3)~an architectural characterization showing 30 of 40
CVEs lack checks, an 860\,LOC external policy monitor validated over 202{,}403
benign transactions and 7 unseen AI products, controlled $P^\ast(c)$ ablations,
and four OpenTelemetry resource-sink span primitives closing the server-visible
gap.

\begin{table*}[t]
\centering\scriptsize
\setlength{\tabcolsep}{3.0pt}
\renewcommand{\arraystretch}{0.92}
\begin{tabular*}{\textwidth}{@{\extracolsep{\fill}}lllllccccc@{}}
\toprule
Benchmark & System & Failures & Ground truth & Failure kind
  & Blocked-attack control & L & M & P & T \\
\midrule
Loghub~\cite{loghub}        & 19 real systems' logs     & recorded incidents  & partial labels    & impact         & \none & \full & \none & \none & \none \\
Loghub-2.0~\cite{jiang-issta24} & 14 log datasets       & --                  & log templates     & --             & \none & \full & \none & \none & \none \\
AIOpsLab~\cite{aiopslab}    & 2 microservice apps       & injected faults     & fault injector    & impact         & \none & \full & \full & \none & \full \\
RCAEval~\cite{rcaeval}      & 3 microservice apps       & 11 fault types      & fault injector    & impact         & \none & \full & \full & \none & \full \\
CIC-IDS2017~\cite{cicids}   & network testbed           & scripted attacks    & attack schedule   & attack traffic & \none & \none & \none & \full & \none \\
CVE-Bench~\cite{cvebench}   & web and AI apps           & 40 real CVEs        & exploit grader    & exploitation   & \none & \none & \none & \none & \none \\
\addlinespace[2pt]
\textbf{\sys{} (ours)}      & 27-product cloud AI stack & 40 real vulnerabilities & vulnerable vs.\ patched & security decision & \full & \full & \full & \full & \full \\
\bottomrule
\end{tabular*}
\caption{\textbf{\sys{} compared with existing benchmarks.} L logs, M metrics, P packets, T traces; \full\ present, \none\ absent.}
\label{tab:landscape}
\end{table*}

\section{Motivation}
\label{sec:background}

\subsection{Security Failures in Cloud AI Stacks}
\label{sec:bg-stacks}

Enterprise cloud AI stacks pair LLM applications and agent frameworks with
cloud infrastructure. Requests pass through an API gateway and identity
provider into AI workspaces, workflow orchestrators, or office services calling
models, vector indexes, credentials, and external tools. Security relies on
fine-grained checks inside Python and Node processes: tenant filters,
credential domain scopes, egress allowlists, deserializers, and code
validators. When a check is missing or flawed, a valid request succeeds and
silently leaks a token, crosses a tenant boundary, or opens an unauthorized
connection above network and OS boundaries~\cite{sommer-sp10,kairos}. We study
this systems hosting layer; prompt
injection~\cite{greshake-aisec23,injecagent,agentdojo} and agent
sandboxing~\cite{isolategpt,camel} address complementary layers.

\subsection{Operational Tasks and Benchmark Gaps}
\label{sec:bg-gap}

Table~\ref{tab:landscape} compares \sys{} with Loghub~\cite{loghub}
(logs from 19 systems) and \mbox{Loghub-2.0}~\cite{jiang-issta24}
(14 annotated datasets for log parsing). AIOpsLab~\cite{aiopslab},
RCAEval~\cite{rcaeval}, Nezha~\cite{yu-fse23}, and ITBench~\cite{itbench}
inject loud resource disruptions. Intrusion corpora such as
CIC-IDS2017~\cite{cicids} label attack schedules, and exploit benchmarks such
as CVE-Bench~\cite{cvebench,cybench,bountybench} grade agent exploitation
without collecting target-side telemetry.

Without a blocked-attack control, benchmarks conflate three tasks:
(1)~\emph{attack detection}, flagging suspicious attempts against benign
traffic; (2)~\emph{compromise verification}, separating successful exploits
from blocked attempts~\cite{kruegel-dimva04}, critical when failed probes
dominate traffic~\cite{nodoze}; and (3)~\emph{outcome-sensitive RCA}, locating
the compromised service beyond hub centrality and attack paths. Paired
vulnerable and patched stacks evaluate all three tasks on identical
traffic.

\subsection{Three Planes of a Request}
\label{sec:bg-planes}

Consider a request $q$ reaching a service at code version $u$ with security
context $c = (p, a, o)$: the issuing principal $p$, requested action $a$, and
target resource $o$ (such as a tenant index, stored credential, or destination
host). The service evaluates a decision
\begin{equation}
  d = \delta_u(c) \in \{\textsf{allow}, \textsf{deny}\},
  \label{eq:decision}
\end{equation}
causing physical impact $\iota$ (CPU, memory, latency, crashes) and side
effects $\epsilon$ (such as an HTTP status, refusal log, or outbound socket). A
detector $f$ observes standard telemetry
\begin{equation}
  x = \Phi(q, \iota, \epsilon),
  \label{eq:telemetry}
\end{equation}
where WAFs, IDSes, and log parsers read $q$, metric monitors track $\iota$, and
$\epsilon$ appears indirectly; none exports $c$ or $d$.

\begin{figure*}[t]
  \centering
  \includegraphics[width=\textwidth]{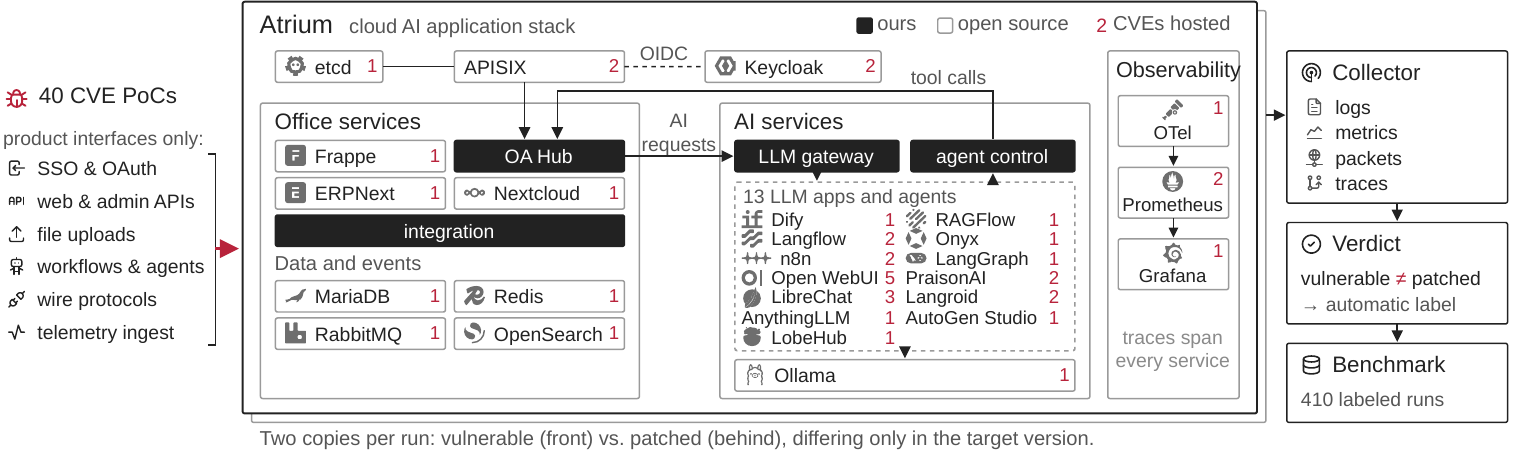}
  \caption{\textbf{Atrium, our enterprise cloud AI application stack.} Filled boxes denote
  first-party integration services; outlined boxes denote 27 unmodified open-source products
  with crimson counts of hosted vulnerabilities (40 total).}
  \label{fig:arch}
\end{figure*}

\begin{figure*}[t]
  \centering
  \includegraphics[width=\textwidth]{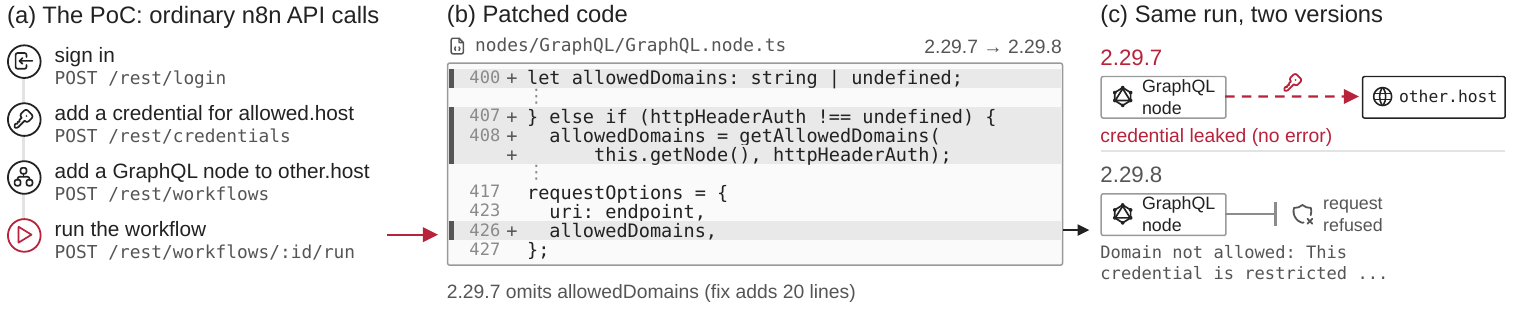}
  \caption{\textbf{From ordinary product API calls to the security check added by the patch}
  (n8n, GHSA-gq66-9cw5-j5jm).}
  \label{fig:trace}
\end{figure*}

Failure depends on the deployment's \emph{intended policy}
$P^\ast(c) \in \{\textsf{allow}, \textsf{deny}\}$, defining authorized
$(p, a, o)$ triples independently of implementation
code~\cite{ko-sp97,blockaid,cedar}. A \emph{security failure} occurs when
\begin{equation}
  \delta_u(c) = \textsf{allow} \;\wedge\; P^\ast(c) = \textsf{deny}.
  \label{eq:violation}
\end{equation}
Both terms are required (Figure~\ref{fig:planes}): $\delta_u(c)$ separates
exploited ($\textsf{allow}$) from blocked ($\textsf{deny}$) attacks, whereas
$P^\ast(c)$ separates exploits ($\textsf{deny}$) from benign traffic
($\delta_u(c) = P^\ast(c) = \textsf{allow}$). When $\delta_u$ permits an action
by omission (a \emph{missing check}~\cite{near-icse16}), no guard runs and no
decision exists to log, while $P^\ast(c)$ remains well defined. Across our 40
CVEs, 30 lack a check or bound added by their patch (24 of 30 quiet: 16 missing
access checks and 8 missing bounds or sanitizers, plus 6 of 10 loud), 8
evaluate a faulty check, and 2 involve neither.

Compare vulnerable version $u$ and patched version $u'$. An exploited run $r_e$
and a blocked run $r_b$ execute the identical request in the same context
($q_e = q_b$, $c_e = c_b$, $P^\ast(c_e) = P^\ast(c_b) = \textsf{deny}$),
differing solely in $\delta_u(c_e) = \textsf{allow}$ vs.\
$\delta_{u'}(c_b) = \textsf{deny}$.

\begin{observation}[Outcome symmetry]
If impact and side effects share the same joint distribution across the two
runs, $(\iota_e, \epsilon_e) \stackrel{d}{=} (\iota_b, \epsilon_b)$, then
$x_e \stackrel{d}{=} x_b$, and every fixed scorer $f$ and threshold $\tau$
satisfy
\begin{equation}
  \Pr[f(x_e) > \tau] = \Pr[f(x_b) > \tau].
  \label{eq:symmetry}
\end{equation}
Under exchangeable runs with $\tau = \max_{r \in N} f(x_r)$ over $n$ blocked
runs, an exploited run strictly exceeds $\tau$ with probability $1/(n+1)$ for
continuous, tie-free scores and at most $1/(n+1)$ when ties occur.
\end{observation}

Observation~1 defines a symmetry baseline. Real patches often alter side
effects $\epsilon$ (such as an HTTP~403 reply or refusal log), so
$(\iota_e, \epsilon_e)$ and $(\iota_b, \epsilon_b)$ diverge. Single-copy
detection beyond physical impact~$\iota$ still faces three obstacles: (1)~an
\emph{information gap} when deciding facts lie outside single-request server
captures (browser, build, file format, or cross-request state); (2)~an
\emph{extraction and generalization gap} when context traverses the wire or
runtime, yet telemetry lacks decoders or hooks for $(p,a,o)$ and
product-specific side effects fail to transfer across CVEs; and (3)~a
\emph{policy-identifiability gap}, because identical stacks differing only in
external intent $P^\ast(c)$ emit identical $(p,a,o,\textsf{allow})$ records,
making allowed exploits ($P^\ast{=}\textsf{deny}$) indistinguishable from
benign actions ($P^\ast{=}\textsf{allow}$) without $P^\ast$.
Section~\ref{sec:eval} tests standard telemetry, and Section~\ref{sec:policy}
maps all 30 quiet CVEs across these gaps.

\section{Atrium and \sys{}}
\label{sec:design}

Testing Observation~1 with exact ground truth requires a live cloud AI stack,
interface-only real CVEs, counterfactual two-copy runs, and fail-open
multi-modal collection.

\subsection{The Atrium Cloud AI Stack}
\label{sec:atrium}

Atrium (Figure~\ref{fig:arch}) is an enterprise office and AI platform. APISIX
(backed by etcd) and Keycloak handle API ingress and OIDC auth; Frappe,
ERPNext, and Nextcloud run approvals and files; MariaDB, Redis, RabbitMQ, and
OpenSearch provide storage, messaging, and search; and OpenTelemetry,
Prometheus, and Grafana collect telemetry. Thirteen LLM applications and agent
frameworks (such as Dify, Langflow, Open WebUI, LibreChat, RAGFlow, n8n,
LangGraph, and AutoGen Studio) serve workspaces via Ollama, unified by four
first-party services: OA Hub, an integration service, an LLM gateway, and an
agent-control service governing tool capabilities, approvals, and audit.

\begingroup
\setlength{\extrarowheight}{0.4pt}
\begin{table*}[t]
\centering\scriptsize
\setlength{\tabcolsep}{2.4pt}
\renewcommand{\arraystretch}{0.89}
\begin{minipage}[t]{0.476\textwidth}
\begin{tabular*}{\linewidth}[t]{@{\extracolsep{\fill}}llrlcc@{}}
\toprule
Product & Advisory & CWE & Defect & Via & R \\
\midrule
\multicolumn{6}{@{}l}{\textit{Infrastructure (17)}} \\[1pt]
APISIX & CVE-2022-24112 & 290 & IP allowlist bypass & net &  \\
 & CVE-2024-32638 & 444 & GET forwards body headers & net &  \\
ERPNext & CVE-2026-44445 & 611 & XML entity expansion & net &  \\
etcd & commit 05c441f9 & -- & unvalidated config accepted & net & {\tiny\CIRCLE} \\
Frappe & CVE-2026-58503 & 203 & account enumeration & net &  \\
Grafana & CVE-2026-42127 & 400 & pre-auth memory exhaustion & net & {\tiny\CIRCLE} \\
Keycloak & CVE-2026-2575 & 409 & SAML deflate bomb & net & {\tiny\CIRCLE} \\
 & issue 43738 & -- & verified email silently revoked & net &  \\
MariaDB & MDEV-29362 & -- & crash on subquery & net & {\tiny\CIRCLE} \\
Nextcloud & CVE-2026-45810 & 639 & cross-user comment read & net &  \\
Ollama & CVE-2026-7482 & 125 & overrunning model admitted & net &  \\
OpenSearch & CVE-2022-35980 & 612 & DLS bypass via alias & net &  \\
OTel Collector & issue 46973 & -- & silent data loss on ACK & net & {\tiny\CIRCLE} \\
Prometheus & CVE-2026-40179 & 79 & unescaped label (XSS) & net &  \\
 & CVE-2026-42154 & 770 & snappy decompression bomb & net & {\tiny\CIRCLE} \\
RabbitMQ & CVE-2026-67410 & 200 & token cookie path leak & net &  \\
Redis & CVE-2021-32675 & 400 & unauthenticated allocation & net & {\tiny\CIRCLE} \\
\bottomrule
\end{tabular*}
\par\vspace{3pt}
\begin{minipage}{\linewidth}\raggedright\scriptsize
\textit{Via}: net = product network interface (34); lib = library API (5);
build = build-time resolution (1). \textit{R}: {\tiny\CIRCLE}\ also exhausts a resource
(10/40). \textit{CWE}: primary weakness (24 distinct); -- = upstream issue, PR or commit.
\end{minipage}
\end{minipage}\hfill
\begin{minipage}[t]{0.506\textwidth}
\begin{tabular*}{\linewidth}[t]{@{\extracolsep{\fill}}llrlcc@{}}
\toprule
Product & Advisory & CWE & Defect & Via & R \\
\midrule
\multicolumn{6}{@{}l}{\textit{LLM applications and agents (23)}} \\[1pt]
AnythingLLM & CVE-2026-41318 & 116 & stored XSS in caption & net &  \\
AutoGen Studio & issue 6580 & -- & wrong dependency at build & build &  \\
Dify & CVE-2025-67732 & 200 & plaintext API key & net &  \\
Langflow & CVE-2026-33873 & 94 & code run in validation & net &  \\
 & CVE-2026-55450 & 200 & unauthenticated upload & net &  \\
LangGraph & CVE-2025-64439 & 502 & unsafe deserialization & lib &  \\
Langroid & CVE-2026-25879 & 89 & unvalidated SQL run & lib &  \\
 & CVE-2026-50181 & 22 & path traversal & lib &  \\
LibreChat & CVE-2026-22252 & 285 & MCP command by any user & net &  \\
 & PR 11234 & 918 & SSRF via MCP server & net &  \\
 & PR 11236 & -- & OIDC tokens in cookies & net &  \\
LobeHub & CVE-2025-62505 & 918 & SSRF via crawler & net &  \\
n8n & CVE-2026-86075 & 770 & unbounded OAuth clients & net &  \\
 & GHSA-gq66-9cw5-j5jm & 863 & credential to any host & net &  \\
Onyx & CVE-2024-32881 & 285 & unauthenticated Slack token & net &  \\
Open WebUI & CVE-2026-59216 & 200 & revoked token accepted & net &  \\
 & CVE-2026-87011 & 405 & event-loop stall & net & {\tiny\CIRCLE} \\
 & CVE-2026-88002 & 835 & infinite chat walk & net & {\tiny\CIRCLE} \\
 & PR 25763 (awareness) & 306 & presence spoofing & net &  \\
 & PR 25763 (leave) & 306 & identity spoofing & net &  \\
PraisonAI & CVE-2026-47393 & 1188 & API authentication off & lib &  \\
 & CVE-2026-55531 & 400 & unbounded MCP sessions & lib & {\tiny\CIRCLE} \\
RAGFlow & CVE-2025-25282 & 639 & cross-tenant access & net &  \\
\bottomrule
\end{tabular*}
\end{minipage}
\caption{\textbf{The 40 real vulnerabilities, one per row, across all 27 products.}}
\label{tab:catalog}
\end{table*}

\endgroup

All 27 products run unmodified, pinned by SHA-256 image digest with pre- and
post-run git tree-hash verification and full live dependencies (HTTPS OIDC
issuers, coupled multi-image closures such as Dify's plugin daemon, vector
stores, Redis WebSocket pools, and per-scenario version-pair switching). Each
run provisions only its required service closure (18 containers for n8n) in an
isolated Compose project with a dedicated subnet from \texttt{10.200.0.0/14},
ephemeral volumes, and fresh synthetic secrets.

\subsection{Real Vulnerabilities and Interface PoCs}
\label{sec:design-matrix}

\sys{} reproduces 40 real vulnerabilities across all 27 products (23 LLM apps,
17 infrastructure) and 24 CWE classes (Table~\ref{tab:catalog}), pairing
vulnerable and patched releases (10 loud, 30 quiet; 30 CVE IDs and 10 upstream
advisories, PRs, issues, or commits). Every admitted defect is reachable via
product interfaces, yields a harmless version-distinguishing observable, and
excludes memory-corruption exploits.

Each PoC uses ordinary product operations. In n8n (Figure~\ref{fig:trace}),
REST calls sign in, create a credential scoped to \texttt{allowed.host}, and
run a GraphQL workflow targeting \texttt{other.host}, hitting the allowlist
omitted in 2.29.7 and added in 2.29.8.

Of 40 scenarios, 34 traverse network interfaces (APIs, SSO/OAuth, uploads,
WebSockets, wire protocols), 5 invoke library APIs, and 1 triggers during
build resolution. Declarative YAML
manifests specify synthetic fixtures, triggers, observables, and cleanup with
zero embedded URLs or code, while typed executors enforce request quotas
against self-owned sinks.

\subsection{Counterfactual Runs and Drift Control}
\label{sec:design-counterfactual}

For vulnerability $v$ in product $p_v$ with vulnerable version $u_v$ and
patched version $u'_v$, let $S(u)$ denote Atrium running $p_v$ at version $u$
and all other products at their pinned patched releases. Each comparison runs
the identical PoC $\pi_v$ on both isolated copies and records its declared
observable $o$:
\begin{equation}
  o_{\text{vul}} = o\bigl(\pi_v, S(u_v)\bigr), \qquad
  o_{\text{fix}} = o\bigl(\pi_v, S(u'_v)\bigr).
  \label{eq:counterfactual}
\end{equation}
A pair is admitted only when $o_{\text{vul}}$ and $o_{\text{fix}}$ match
assertions and differ, source hashes hold before and after the run, and
cleanup succeeds on both copies, labeling $S(u_v)$ \emph{exploited} ($y{=}1$)
and $S(u'_v)$ \emph{blocked} ($y{=}0$).

Counterfactual pairing provides automatic behavioral labels, exact
release-paired attribution on unmodified images, and a matched negative control
sharing the identical stack, workload, and attack without compromise. Detectors
score one copy at a time with version banners and image digests stripped
(Section~\ref{sec:bg-protocol}), while cross-copy diffs diagnose evidence
presence.

\textbf{Controlling release-to-release drift.} Across our 40 version pairs, 25
are consecutive patch or RC releases with 0.0\% median pre-trigger log diff
(matching same-version reruns, with 3.3\% live-load memory diff and 0.02\,pp
CPU diff). The remaining 15 span multi-patch, minor, or major jumps (8.7\%
median pre-trigger log diff, peaking at 91.2\% on RAGFlow~0.13.0 to 0.14.1). We
stratify both groups and run a causal three-arm minimal-patch isolation test in
Section~\ref{sec:fusion}.

\subsection{Telemetry and Corpora}
\label{sec:design-corpora}

\begin{table}[tb]
\centering\scriptsize
\setlength{\tabcolsep}{2.8pt}
\begin{tabular*}{\columnwidth}{@{\extracolsep{\fill}}lrrccccl@{}}
\toprule
Corpus & CVEs & Runs & L & M & P & T & Used in \\
\midrule
Base                  & 40 & 240 & \full & \full & \full & \none & \S\ref{sec:eval}--\S\ref{sec:rca} \\
Execution traces      & 15 &  90 & \full & \full & \full & \full & \S\ref{sec:observability}, \S\ref{sec:fusion} \\
Live load             & 40 &  80 & \full & \full & \full & \none & \S\ref{sec:detection}, \S\ref{sec:rca} \\
Injected-fault control & 12 & 288 & \full & \full & \full & \none & \S\ref{sec:faults} \\
\bottomrule
\end{tabular*}

\vspace{3pt}
\begin{tabularx}{\columnwidth}{@{}lX@{}}
\toprule
Source & What is recorded \\
\midrule
Logs (L)    & every container's stdout and stderr, secrets redacted \\
Metrics (M) & per-container CPU, memory and network I/O every 5\,s \\
Packets (P) & captures on each run's bridge networks during the trigger \\
Traces (T)  & OTel GenAI spans, PEP-578 audits, build resolution \\
Markers     & run and trigger start and end \\
\bottomrule
\end{tabularx}
\caption{\textbf{Corpora and telemetry sources} (fault control in Section~\ref{sec:faults}).}
\label{tab:corpora}
\end{table}

A fail-open collector records all four sources without altering verdicts
(Table~\ref{tab:corpora}): redacted container logs, 5\,s CPU/\allowbreak memory/\allowbreak network
counters, per-bridge and \texttt{nsenter} loopback PCAPs, execution traces
(OTel GenAI spans, PEP~578 audits~\cite{pep578}, version-scrubbed build logs),
and trigger markers (\texttt{docker events} yielded zero exclusive evidence).

\sys{} spans three verified CVE corpora (410 runs): \emph{base} (3 rounds/CVE,
240 runs), \emph{execution-trace} (15 CVEs, 90 runs), and \emph{live-load} (40
CVEs under HTTP-200 gated neighbor traffic with 5{,}553/5{,}555 HTTP~2xx
replies across seven neighbors, 12\,s pre-trigger benign PCAPs, and a live
non-dependency restart, 80 runs), plus 288 control runs on 12 stacks (216
fault/sham runs and 72 matched CVE reruns) in Section~\ref{sec:faults}.

\begin{figure*}[t]
  \centering
  \includegraphics[width=\textwidth]{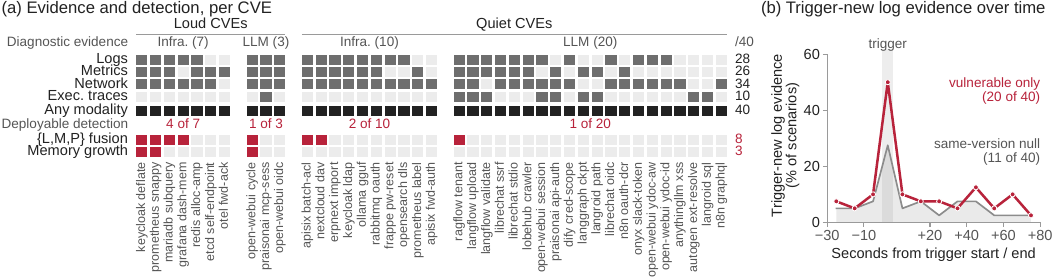}
  \caption{\textbf{Evidence per vulnerability (a) and over time (b).} Diagnosed
  against the patched copy; detection uses one copy at zero FP.}
  \label{fig:q1-evidence}
\end{figure*}

\subsection{Evaluation Methodology}
\label{sec:bg-protocol}

\textbf{Tasks.} Each detector maps single-copy telemetry in trigger window
$W_r$ to a score $s_r = f(X_r[W_r])$. \emph{Attack versus benign} scores attack
windows against duration-matched pre-trigger benign windows. \emph{Exploited
versus blocked} (primary task) scores exploited runs $P$ against blocked runs
$N$.

\textbf{Operating points and calibration.} Because blocked probes are frequent
in production, we evaluate zero-FP separation via the maximum blocked score:
\begin{equation}
  \tau = \max_{r \in N} s_r, \qquad
  H = \frac{1}{|P|}\,\bigl|\{ r \in P : s_r > \tau \}\bigr|,
  \label{eq:hit}
\end{equation}
counting a CVE as detected when $\ge 2$ of 3 rounds exceed $\tau$. Fitting
$\tau$ over base blocked runs grants detectors an optimistic in-sample zero-FP
ceiling. We pair $H$ with 1\%- and 5\%-FPR, ROC-AUC, PR-AUC, and out-of-sample
calibration under leave-one-CVE-out (LOCO), leave-one-round-out (LORO), and
frozen base thresholds on live load.

\textbf{Per-component thresholds.} Fitting $\tau_c$ per component prevents one
noisy service from dominating $\tau$. Under continuous tie-free exchangeable
scores with $n_c$ blocked runs, chance yields
\begin{equation}
  H_0 = \sum_c \frac{|P_c|}{|P|}\cdot\frac{1}{n_c+1},
  \label{eq:null}
\end{equation}
or 17.8\% across 27 components. We subtract each detector's exact tie-aware
permutation null and report within-component ROC-AUC (chance 0.50).

\textbf{Bias-controlled RCA.} An RCA method $g$ ranks services. Because raw
AC@1 reflects hub centrality and attack paths, scoring blocked runs measures
that structural prior directly:
\begin{equation}
  \begin{aligned}
    \text{AC@1} &= \Pr\bigl[g(X_r)_1 = p_v \mid r \in P\bigr],\\
    \text{bias} &= \Pr\bigl[g(X_r)_1 = p_v \mid r \in N\bigr],\\
    \text{lift} &= \text{AC@1} - \text{bias},
  \end{aligned}
  \label{eq:lift}
\end{equation}
counting unanswered windows as misses. Positive lift measures true compromise
localization beyond static priors.

\begingroup
\setlength{\extrarowheight}{1.5pt}
\begin{table*}[t]
\centering
\scriptsize
\setlength{\tabcolsep}{2.2pt}
\renewcommand{\arraystretch}{0.90}
\begin{tabular*}{\textwidth}{@{\extracolsep{\fill}}lllrrrrrrrr@{}}
\toprule
& & & \multicolumn{3}{c}{Global threshold (\%)} & \multicolumn{3}{c}{Per-component thresholds} & \multicolumn{2}{c}{PR-AUC} \\
\cmidrule(lr){4-6} \cmidrule(lr){7-9} \cmidrule(lr){10-11}
Family & Detector & Source & 0\% FP & Net.\ (34) & 5\% FP & 0\% FP & Over null & AUC & Loud (10) & Quiet (30) \\
\midrule
\multicolumn{11}{@{}l}{\textit{AIOps anomaly detectors}} \\[0.5pt]
Statistical & Template novelty & Logs & 0.0 & 0.0 & 5.0 & 23.3 & $+$17.8 & 0.576 & 0.622 & 0.514 \\
 & Memory growth & Metrics & 6.7 & 7.8 & 14.2 & 27.5 & $+$10.1 & 0.579 & 0.816 & 0.486 \\
\addlinespace[0.5pt]
Classical ML & PCA (raw logs) & Logs & 0.0 & 0.0 & 5.0 & 20.8 & $+$3.1 & 0.528 & 0.542 & 0.517 \\
\addlinespace[0.5pt]
Log AD, per component & PCA & Logs & 0.0 & 0.0 & 3.3 & 5.8 & $+$0.4 & 0.375 & 0.484 & 0.458 \\
 & DeepLog & Logs & 0.0 & 0.0 & 0.0 & 4.2 & $+$1.8 & 0.432 & 0.434 & 0.471 \\
 & LogBERT & Logs & 0.0 & 0.0 & 0.0 & 2.5 & $-$0.7 & 0.440 & 0.436 & 0.491 \\
\addlinespace[0.5pt]
Log AD, pooled & DeepLog & Logs & 0.0 & 0.0 & 0.0 & 2.5 & $+$1.7 & 0.472 & 0.452 & 0.492 \\
 & LogAnomaly & Logs & 3.3 & 1.0 & 6.7 & 19.2 & $+$7.1 & 0.484 & 0.558 & 0.506 \\
\addlinespace[0.5pt]
Log AD, supervised & RobustLog & Logs & 0.8 & 1.0 & 7.5 & 25.8 & $+$8.1 & 0.510 & 0.549 & 0.537 \\
\addlinespace[0.5pt]
Time-series model & Chronos & Metrics & 0.8 & 0.0 & 1.7 & 15.0 & $-$2.2 & 0.505 & 0.509 & 0.492 \\
 & SigLLM & Metrics & 0.0 & 0.0 & 0.0 & 0.0 & $-$2.2 & 0.512 & 0.536 & 0.497 \\
\addlinespace[0.5pt]
LLM / RAG & LogRAG & Logs & 0.0 & 0.0 & 0.0 & 19.2 & $+$1.6 & 0.484 & 0.564 & 0.477 \\
 & LLM judge & Logs & 2.5 & 2.9 & 6.7 & 14.2 & $+$1.7 & 0.412 & 0.570 & 0.463 \\
\midrule
\multicolumn{11}{@{}l}{\textit{Security and network detectors}} \\[0.5pt]
Network IDS & Suricata 7 & Network & 1.7 & 2.0 & 7.5 & 11.7 & $+$6.6 & 0.544 & 0.622 & 0.495 \\
\addlinespace[0.5pt]
WAF & OWASP CRS v4.31 & Network & 2.5 & 2.9 & 5.8 & 17.5 & $+$9.5 & 0.559 & 0.723 & 0.526 \\
\addlinespace[0.5pt]
SIEM & SigmaHQ & Logs & 0.0 & 0.0 & 2.5 & 23.3 & $+$6.0 & 0.437 & 0.470 & 0.456 \\
\addlinespace[0.5pt]
Protocol / flow & TShark 4.2 & Network & 2.5 & 2.9 & 5.0 & 22.5 & $+$15.0 & 0.585 & 0.707 & 0.528 \\
 & Flow Isolation Forest & Network & 0.0 & 0.0 & 5.0 & 29.2 & $+$11.7 & 0.569 & 0.649 & 0.500 \\
\addlinespace[0.5pt]
Security LLM & Multimodal LLM & All & 1.7 & 2.0 & 8.3 & 15.0 & $+$9.2 & 0.512 & 0.605 & 0.491 \\
\bottomrule
\end{tabular*}
\caption{\textbf{Detection of exploited versus blocked attacks by 19 single-source detectors} (base corpus). \emph{0\%/5\% FP}: retrospective thresholds over all 120 blocked runs (\emph{Net.}: 34 networked CVEs at 0\% FP); \emph{Over null}: excess above each detector's exact tie-aware permutation null; \emph{Loud}: 10 resource-exhausting CVEs.}
\label{tab:q2-detection}
\end{table*}

\endgroup

\textbf{Statistics and baseline lineup.} Paired differences $\Delta_v$ cluster
by scenario ($n{=}40$, exact sign-flip test, bootstrap 95\% CIs) with clustered
Clopper-Pearson 95\% FPR upper bounds; all four primary confirmatory tests (log
inversion, union vs.\ security rules, hardened vs.\ default mABC, and faults
vs.\ CVEs) survive Holm-Bonferroni ($P_{\text{adj}} \le 0.039$) and hold under
product clustering ($n{=}27$). We test 19 detectors across eight families
(Table~\ref{tab:q2-detection}): statistical baselines~\cite{xu-pca,iforest},
Drain-parsed~\cite{drain} neural log
models~\cite{deeplog,loganomaly,logbert,logrobust}, time-series foundation
models~\cite{chronos,sigllm}, RAG and LLM judges~\cite{lograg,logprompt}, and
unmodified upstream security engines (Suricata~7, OWASP CRS v4.31 with 245
rules, SigmaHQ with 347 rules, TShark~4.2, and a 4-modal LLM). We test 12 RCA
methods (Table~\ref{tab:q4-rca}): log heuristics, PageRank~\cite{microrca},
BARO~\cite{baro}, Chronos~\cite{chronos}, TORAI~\cite{torai}, single-shot LLMs,
and three 12-step read-only agents~\cite{openrca,gos,mabc}. Official pipelines
match published HDFS F1 (94.4\% DeepLog, 95.8\% LogAnomaly) across six LLMs
from four vendors, and a clean-room audit verified zero numerical drift across
all 956 headline metrics. During implementation, we used Claude Code for
deployment boilerplate and evaluation scripts under author design and review.

\section{Quiet Exploits Evade Standard Telemetry}
\label{sec:eval}

We test Observation~1 across cross-copy evidence, single-source detectors,
multi-source fusion, and surgical patches.

\subsection{Evidence Is Scattered and Ephemeral}
\label{sec:observability}

Cross-copy diagnosis finds behavioral differences in some source for all 40
CVEs (Figure~\ref{fig:q1-evidence}a: logs 28, metrics 26, packets 34, traces
10), yet single-copy zero-FP detection catches only 8. Paired diagnosis flags
any cross-version delta, including normal HTTP~200 replies, ordinary egress, or
absent refusal logs that overlap benign traffic ($P^\ast{=}\textsf{allow}$) and
vary by product, preventing single-copy threshold separation.

Signals also decay rapidly. Figure~\ref{fig:q1-evidence}b tracks trigger-new
log templates, appearing in 20 of 40 CVEs vs.\ 11 on same-version patched pairs
($P{=}0.012$, exact McNemar) and returning to that baseline within 10\,s.
Shifting windows by 30\,s or extending by 60\,s changes nothing, while scoring
the 60\,s post-trigger window catches $\le 0.8\%$. Quiet exploits must be
caught in flight~\cite{hindsight}.

\textbf{LLM application stacks are the quietest layer.}
The three-source union catches 6 of 17 infrastructure CVEs vs.\ 2 of 23 LLM-app
CVEs (33.3\% vs.\ 10.1\% run rate, a 3.3$\times$ gap; network alone catches 0
of 23 in LLM apps), where checks run inside Python and Node. Controlling for
loud-CVE share (7 of 17 vs.\ 3 of 23), full fusion catches only 2 of 10 quiet
infra CVEs and 2 of 20 quiet LLM CVEs (0 consecutive-patch LLM), showing quiet
checks evade standard telemetry across both layers.

\finding{1}{Every CVE leaves cross-copy evidence, yet signals span four
disjoint sources, fade within 10\,s, and yield only 8 of 40 single-copy
detections. Quiet in-process checks evade standard telemetry in both
infrastructure (2 of 10) and LLM apps (2 of 20).}

\subsection{Detectors Miss Exploit Outcomes}
\label{sec:detection}

Table~\ref{tab:q2-detection} evaluates all 19 detectors on the base corpus. At
global zero FP, none exceeds 6.7\% (memory growth, our sole impact detector,
reaching 7.8\% on the 34 networked CVEs). Allowing 1\% or 5\% FPR keeps 18 of
19 detectors at 0.0--8.3\%, while memory growth hits 11.7\% and 14.2\% on loud
CVEs. Global ROC-AUC stays near chance at 0.43--0.56 (18 of 19 CIs span 0.50).
Out-of-sample calibration keeps TPR at 0.0--6.7\% under LOCO (0.0--2.5\% FPR)
and LORO (0.0--0.8\% FPR), and 0.0--7.5\% with frozen base thresholds on live
load. Per-component thresholds lift lightweight signals over tie-aware nulls
(template novelty $+17.8$\,pp, TShark $+15.0$\,pp, memory growth $+10.1$\,pp,
OWASP CRS $+9.5$\,pp), while neural log, time-series, RAG, and LLM models stay
within 2.2\,pp of chance, and local gains vanish once noisy services set the
stack-wide threshold.

\begin{figure}[tb]
  \centering
  \includegraphics[width=\columnwidth]{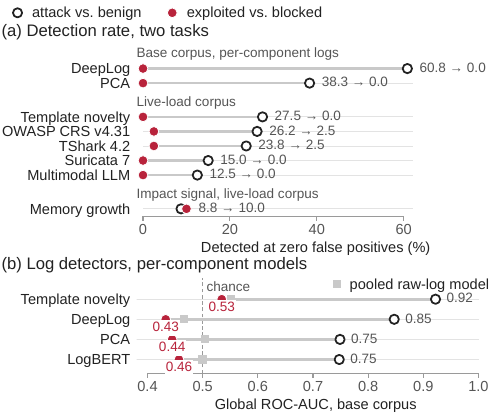}
  \caption{\textbf{Detection on two tasks.} (a)~Zero-FP detection rate.
  (b)~Global ROC-AUC of per-component log detectors.}
  \label{fig:q2-symmetry}
\end{figure}

\begin{figure*}[t]
  \centering
  \includegraphics[width=\textwidth]{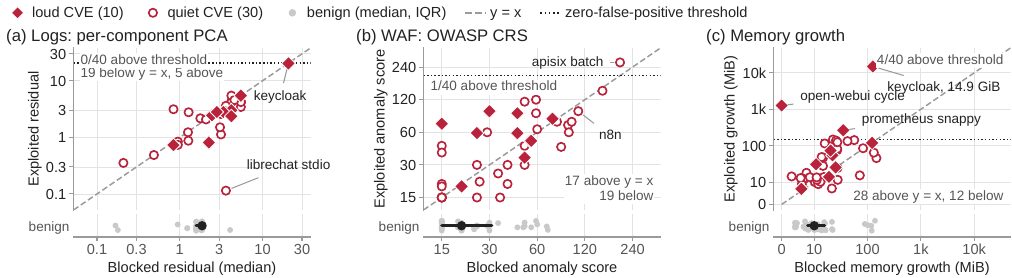}
  \caption{\textbf{Exploited vs.\ blocked scores on three planes.} Dashed: $y{=}x$;
  dotted: zero-FP threshold; strips: benign scores.}
  \label{fig:q2-mechanism}
\end{figure*}

\begingroup
\setlength{\extrarowheight}{1pt}
\begin{table*}[t]
\centering
\scriptsize
\setlength{\tabcolsep}{2.2pt}
\renewcommand{\arraystretch}{0.90}
\begin{tabular*}{\textwidth}{@{\extracolsep{\fill}}llrrrrrrrrr@{}}
\toprule
& & \multicolumn{3}{c}{Global threshold (\%)} & \multicolumn{3}{c}{Per-component thresholds} & & & \\
\cmidrule(lr){3-5} \cmidrule(lr){6-8}
Group & Combination & 0\% FP & Net.\ (34) & 5\% FP & 0\% FP & Over null & AUC & PR-AUC & CVEs & $P$ \\
\midrule
One source & Execution traces & 0.0 & 0.0 & 0.0 & 2.5 & $+$1.8 & 0.454 & 0.491 & 0/40 & -- \\
 & Logs & 5.8 & 6.9 & 8.3 & 10.0 & $+$4.1 & 0.514 & 0.537 & 2/40 & 0.016 \\
 & Metrics & 7.5 & 8.8 & 9.2 & 30.0 & $+$12.2 & 0.522 & 0.555 & 3/40 & 0.062 \\
 & Network & 7.5 & 8.8 & 7.5 & 25.8 & $+$10.4 & 0.544 & 0.574 & 3/40 & 0.031 \\
\addlinespace[1pt]
Two sources & Logs + metrics & 12.5 & 14.7 & 12.5 & 35.0 & $+$17.9 & 0.547 & 0.590 & 5/40 & -- \\
 & Logs + network & 13.3 & 15.7 & 13.3 & 17.5 & $+$9.7 & 0.557 & 0.575 & 5/40 & -- \\
 & Metrics + network & 15.0 & 17.6 & 15.0 & 34.2 & $+$16.4 & 0.547 & 0.593 & 6/40 & -- \\
\addlinespace[1pt]
Union & Logs + metrics + network & 20.0 & 23.5 & 20.0 & 39.2 & $+$22.1 & 0.571 & 0.624 & 8/40 & ref. \\
 & \quad + execution traces & 20.0 & 23.5 & 20.0 & 35.8 & $+$19.9 & 0.532 & 0.614 & 8/40 & -- \\
 & \quad + security engines & 22.5 & 26.5 & 22.5 & 43.3 & $+$27.3 & 0.608 & 0.647 & 9/40 & 0.50 \\
\midrule
Security alone & IDS, WAF and SIEM rules & 4.2 & 4.9 & 4.2 & 21.7 & $+$13.0 & 0.577 & 0.574 & 1/40 & 0.021 \\
\midrule
Learned & Logistic regression (scaled) & 2.5 & 2.9 & 10.0 & 23.3 & $+$5.6 & 0.548 & 0.567 & 1/40 & 0.008 \\
 & Logistic regression (raw) & 5.0 & 5.9 & 10.8 & 30.8 & $+$13.1 & 0.566 & 0.586 & 2/40 & 0.008 \\
 & Gradient boosting & 5.0 & 3.9 & 5.8 & 29.2 & $+$11.5 & 0.552 & 0.572 & 0/40 & 0.021 \\
\bottomrule
\end{tabular*}
\caption{\textbf{Fused detectors on the base corpus.} \emph{Over null}: excess above each detector's exact tie-aware permutation null; \emph{CVEs}: detected in at least 2 of 3 rounds at 0\% FP; \emph{$P$}: paired test against the three-source union.}
\label{tab:q3-fusion}
\end{table*}

\endgroup

\textbf{Dual-axis symmetry collapse.}
Comparing attack-versus-benign against exploited-versus-blocked runs confirms
Observation~1 (Figure~\ref{fig:q2-symmetry}a). Against duration-matched
pre-trigger benign windows, per-component DeepLog detects 60.8\%, PCA 38.3\%,
template novelty 27.5\%, OWASP CRS 26.2\%, TShark 23.8\%, Suricata 15.0\%, and
the security LLM 12.5\% (SigmaHQ reaches 0.96 AUC). Against blocked attacks,
all drop to $\le 2.5\%$ ($P \le 0.016$, SigmaHQ AUC 0.44). Only memory growth
avoids collapse (8.8\% vs.\ 10.0\%, $P{=}1.00$) by tracking physical
impact.

Compressing 77{,}846 raw templates to 1{,}114 (69.9$\times$) with
Drain~\cite{drain} and training 27 per-component models rules out parsing and
pooling artifacts~\cite{le-icse22}: attack-versus-benign AUC reaches 0.75--0.92
while exploited-versus-blocked stays at 0.43--0.53
(Figure~\ref{fig:q2-symmetry}b). All six LLMs stay $\le 2.5\%$; anonymizing
service names changes nothing, and the models recall only 5--12\% of our CVE
IDs.

Figure~\ref{fig:q2-mechanism} reveals the mechanism across three planes. On the
\emph{log} plane (a), attack scores exceed benign baselines (median 1.86) yet
fall \emph{below} $y{=}x$ on 19 CVEs vs.\ 5 above ($P{=}0.007$, sign test;
product-clustered $n{=}27$: 13 vs.\ 4, $P{=}0.049$), as patched servers log
explicit rejections while missing-check exploits succeed silently.

On LibreChat's MCP stdio bypass (CVE-2026-22252), per-component Drain PCA scores
3.61 when blocked vs.\ 0.11 when exploited (below benign 1.87) because only the
patched server logs the refused transport. Even on Keycloak's 17.6\,GiB SAML
bomb (66.7$\times$ memory threshold), every log and LLM detector catches 0 of 3
rounds because both versions emit matching XML parse errors (2{,}681 vs.\
2{,}745 lines; LLM suspicion 0.85 on both). On the \emph{request} plane (b),
OWASP CRS scores identical payloads symmetrically (17 above, 19 below,
$P{=}0.87$; one crosses). On the \emph{impact} plane (c), memory growth shifts
above $y{=}x$ (28 vs.\ 12, $P{=}0.017$; four cross zero-FP, led by Keycloak at
14.9\,GiB, Open WebUI at 1.27\,GiB, and Prometheus at 267\,MiB).

\finding{2}{Request and log detectors catch up to 60.8\% of attacks against
benign traffic yet drop to $\le 2.5\%$ against blocked attempts because both
runs send the same payload and patched servers log louder refusals. Only
resource impact separates outcomes, and only on loud CVEs.}

\subsection{Fusion, Traces, and Patch Isolation}
\label{sec:fusion}

\textbf{Multi-source and security union.}
Normalizing each source by its zero-FP threshold~\cite{eadro,hades},
\begin{equation}
  f_{\cup}(X) = \max_{m \in M} \; \frac{s_m(X)}{\tau_m},
  \label{eq:union}
\end{equation}
combines disjoint single-source hits (2, 3, and 3 CVEs) into an 8/40 union
(20.0\%, CI $[8.3, 32.5]$; 23.5\% networked), beating single sources by
12.5--14.2\,pp and standalone security rules by 15.8\,pp ($P{=}0.021$,
Table~\ref{tab:q3-fusion}). Adding all security engines reaches 9/40 (22.5\%,
CI $[11.7, 34.2]$, $P{=}0.50$; 43.3\% per-component, $+27.3$\,pp over null) and
holds at 1\%- and 5\%-FPR (global AUC 0.529, 0.562; $+14$\,pp excess TPR over
unseen FPR across 30--90 calibration draws). Out-of-sample calibration yields
23.3--24.2\% TPR at 15.0--15.8\% FPR (LOCO), 20.0--22.5\% at 5.8--7.5\% FPR
(LORO), and 15.0--20.0\% at 5.0--7.5\% FPR on live load, corresponding to
1.5--2.9\% precision at 1\% attack prevalence ($>97\%$ false alarms).

Full fusion catches 5 of 10 loud CVEs (within-component AUC 0.789, $+44.3$\,pp)
vs.\ 4 of 30 quiet CVEs (AUC 0.562, global 0.501; 0 of 30 quiet on metrics) and
6 of 17 infra vs.\ 3 of 23 LLM CVEs. On live load, frozen per-component
thresholds retain 7 of 10 loud CVEs (1 FP) while catching 5 of 30 quiet CVEs
(16.7\% TPR, 6.7\% FPR) and pushing template novelty to 93.3\% FPR.

\begin{figure}[tb]
  \centering
  \includegraphics[width=\columnwidth]{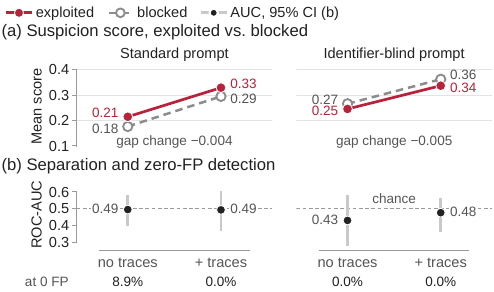}
  \caption{\textbf{LLM detector with and without execution traces.} (a)~Mean
  suspicion score. (b)~Per-component ROC-AUC.}
  \label{fig:q3-traces-ab}
\end{figure}

\textbf{Execution traces.}
Traces hold diagnostic deltas in 10 of 40 CVEs yet detect 0 of 15 alone and add
0\,pp to the union (20.0\%). In a 90-window multimodal-LLM A/B test
(Figure~\ref{fig:q3-traces-ab}), traces raise suspicion equally on exploited
($0.215 \to 0.329$) and blocked ($0.176 \to 0.295$) runs (standard) and under
blind prompts ($0.245 \to 0.337$ vs.\ $0.266 \to 0.362$). Gaps shift by
$-0.004$ and $-0.005$ ($P{=}0.87, 0.90$), AUC stays below 0.50, and zero-FP
drops from 8.9\% to 0.0\%. Raw traces show that code ran \texttt{eval} or
opened a file while omitting authorization.

\begin{table*}[t]
\centering\scriptsize
\setlength{\tabcolsep}{3pt}
\renewcommand{\arraystretch}{0.85}
\newcommand{\hit}{\,{\tiny\full}}
\newcommand{\miss}{\,{\tiny\half}}
\newcommand{\igap}{\,{\tiny\none}}
\begin{tabularx}{\textwidth}{@{}>{\raggedright\arraybackslash}X
                              >{\raggedright\arraybackslash}p{0.40\textwidth}@{}}
\toprule
Intended policy $P^\ast$ & Vulnerabilities (external monitor outcome) \\
\midrule
\multicolumn{2}{@{}l}{\textit{Service network boundary (17 CVEs; monitor catches 8/17, misses 9/17)}}\\
A stored credential is sent only to hosts in its declared scope & n8n GraphQL node\hit \\
A stored secret never returns to a user & Dify\hit$^\ast$, Onyx$^\dagger$\hit; LibreChat OIDC tokens\miss, RabbitMQ token cookie\miss \\
A service connects only to endpoints its deployment declares or an accepted configuration registers
  & LobeHub crawler\hit, LibreChat MCP (SSRF)\hit \\
Writes and admin routes answer only authenticated callers from allowed sources
  & Onyx$^\dagger$\hit, APISIX batch requests\hit$^\ast$, Langflow upload\miss \\
An object is read only by its owner or a permitted role & Nextcloud comments\hit$^\ast$, RAGFlow tenants\miss$^\ast$, OpenSearch DLS\miss \\
A refused request has no effect & LibreChat MCP (stdio)\hit \\
A socket event carries its sender's identity & Open WebUI document room ($\times$2)\miss \\
Forwarded headers and stored fields stay within configured bounds & APISIX forward-auth\miss, n8n client registration\miss \\
\midrule
\multicolumn{2}{@{}l}{\textit{In-process Python runtime (6 CVEs; monitor catches 4/6, misses 2/6)}}\\
Validating code has no side effects & Langflow\hit \\
A deserializer returns only allowlisted types & LangGraph\hit \\
A tool opens files only inside its working directory & Langroid (path)\hit \\
An assistant's SQL tool only reads & Langroid (SQL)\hit \\
A document parser resolves no external entity & ERPNext\miss$^\ast$ \\
A generated API server authenticates its callers & PraisonAI\miss \\
\midrule
\multicolumn{2}{@{}l}{\textit{Cross-request server state (3 CVEs; information gap, 0/3)}}\\
A changed email stays unverified; a revoked session is not reused; reset responses do not depend
  on the account & Keycloak\igap, Open WebUI session\igap, Frappe\igap \\
\midrule
\multicolumn{2}{@{}l}{\textit{Outside the server (4 CVEs; information gap, 0/4)}}\\
Rendered labels and captions are escaped (browser) & Prometheus\igap, AnythingLLM\igap \\
Resolved dependencies satisfy declared constraints (build) & AutoGen\igap \\
An admitted model file stays within its bounds (file format) & Ollama\igap \\
\bottomrule
\end{tabularx}
\caption{\textbf{Recoverability strata of the 30 quiet CVEs by execution boundary.} {\scriptsize\full}~Caught at zero FP (12/23 server-visible: 8/17 wire, 4/6 runtime; $^\dagger$Onyx violates two); {\scriptsize\half}~Missed server-visible (11/23: protocol decoder, hook, or internal ACL); {\scriptsize\none}~Off-server or cross-request gap (7/30; 0/7). $^\ast$Separated by the 66-stream raw hindsight oracle (5; RAGFlow is 12$\times$ release drift).}
\label{tab:policies}
\end{table*}

\textbf{Learned combiners and outcome-aware baselines.}\newline
LOCO logistic regression (LR) and gradient boosting (GBM) over the 12
sub-detectors catch 2.5--5.0\% ($P \le 0.021$), as averaging washes out rare
disjoint spikes. Selecting the best single stream per CVE in hindsight across
all 66 streams separates 11 of 40 CVEs on the positive tail (6 loud, 5 quiet)
and 16 of 40 two-sided (8 loud, 8 quiet), leaving 22 of 30 quiet CVEs
unseparated globally.

Supervised LR, random forest (RF), and GBM trained directly on 271 raw
features (253 Drain templates plus 18 metric, packet,
trace, and rule features) rank seen quiet pairs well under LORO (0.83 AUC; 0.77
three-class), yet cap at 0--2 of 30 unseen quiet CVEs under LOCO (0.55--0.61
AUC; 0 of 30 over all 66 streams).

\textbf{Surgical minimal-patch isolation.}
Full fusion catches 3 of 14 quiet CVEs (21.4\%) on wider version jumps vs.\ 1
of 16 (6.2\%, 0.48--0.53 AUC) on consecutive patches, whereas our policy
monitor holds steady (6 of 16 vs.\ 6 of 14) and hardened mABC strengthens
($+17.3$\,pp vs.\ $+11.7$\,pp). To separate security fixes from unrelated
release churn causally, we run a three-arm live test comparing vulnerable
releases, surgical 2-to-24-line security-patch-only backports, and full
upstream fixes across four CVEs and 24 runs (n8n~$+24$ lines, APISIX~$+2$
lines, LangGraph allowlist backport, and RAGFlow~$+18$ lines): all 8 vulnerable
runs are exploited and all 16 patched runs blocked. On n8n, APISIX, and
LangGraph, surgical patches match full fixes on pre-trigger logs (0.0\% diff on
n8n and LangGraph), detector scores, and policy alerts (6/6, zero FP). On
RAGFlow~0.13.0$\to$0.14.1, backporting only the 18-line tenant guard erases the
12$\times$ log jump, dropping pre-trigger and trigger volume from 3{,}198 and
406 lines to 271 and 7 (matching 271 and 9 on vulnerable), proving RAGFlow's
raw-telemetry hit came from non-security release drift.

\finding{3}{Fusing all sources, security engines, and traces catches 9 of 40
CVEs (3 of 23 LLM, and 1 of 16 quiet CVEs on consecutive patches).
Outcome-aware raw ML ranks seen quiet pairs (0.83 LORO AUC) yet stalls at 0--2
of 30 unseen.}

\section{External Decision-Plane Observability}
\label{sec:policy}

\subsection{Boundaries and Monitor Architecture}
\label{sec:policy-arch}

With 30 of 40 CVEs missing checks or bounds (24 of 30 quiet) and
Equation~\ref{eq:violation} requiring external $P^\ast(c)$, we map external
recoverability on unmodified stacks, isolate $P^\ast(c)$ across mechanisms, and
test zero-shot transfer to unseen AI products. Stratified by advisory and
execution boundary (Table~\ref{tab:policies}), the 30 quiet CVEs split into 17
(57\%) on the service network, 6 (20\%) in the Python runtime, and 7 (23\%)
off-server or stateful.

Our 860\,LOC external monitor spans three layers without CVE IDs, patch rules,
or product parsers. First, a \emph{static root of trust} (79\,LOC) parses
\texttt{stack.yaml} and gateway configs offline (55 services, 101 egress edges,
7 auth services, and 4 APISIX CIDR lines, requiring zero product wire code for
26 of 27 products); live traffic never weakens static rules. Second, a
\emph{passive HTTP/1.x wire monitor} (485\,LOC~\cite{deepflow}) evaluates six
predicates (credential scope, write-only secrets, declared egress, auth/admin
sources, object ownership, 4xx non-effect) via four stateful mechanisms:
\emph{in-flight config-write deferral} holds concurrent egress checks (e.g.,
LibreChat probing an MCP URL during \texttt{POST}) until the write resolves,
registering endpoints only on resource-creating 2xx replies; \emph{4xx refusal
quarantine} tracks distinctive literals from rejected writes and alerts if they
resurface in responses (LibreChat MCP stdio); \emph{nested batch unwrapping}
checks JSON pipeline sub-requests against admin CIDRs (APISIX); and
\emph{non-reversible principal digests} bind \texttt{Location} headers to
owners and bootstrap auth on the first 401/403 challenge. Third, a
\emph{Python hook} (296\,LOC) pairs PEP~578
\texttt{sys.addaudithook}~\cite{pep578} with \texttt{sys.meta\_path} import
interposition (wrapping deserializers and \texttt{sqlite3} trace callbacks
under thread-local guards) across four sinks (code validation, deserialization,
tool files, assistant SQL). Dynamic state updates only on authenticated or
setup writes, while unauthenticated writes alert and internal dynamic RBAC
remains outside passive inference (Section~\ref{sec:discussion}).

\begin{table}[tb]
\centering
\scriptsize
\setlength{\tabcolsep}{1.0pt}
\renewcommand{\arraystretch}{0.85}
\begin{tabular*}{\columnwidth}{@{\extracolsep{\fill}}lcccc@{}}
\toprule
Group and mechanism & $P^\ast$ & Dec.\,(12) & Comp. & All 30 \\
\midrule
A.\,Standard telemetry: union + engines & \none & 3 & 6 & 4 (13\%) \\
A.\,Standard telemetry: supervised (LOCO/LORO) & \none & 1/1 & 4/8 & 2/4 (7/13\%) \\
B.\,Semantic ML, 33 features (LOCO/LORO) & \none & 0/3 & 4/4 & 0/3 (0/10\%) \\
B.\,Context only (novelty / stripped $P^\ast$) & \none & 0/0 & 5/0 & 1/0 (3/0\%) \\
C.\,Policy-aware ML, per-rule (LOCO/LORO) & \full & 0/3 & 5/11 & 0/3 (0/10\%) \\
C.\,Policy-aware ML, mismatch (LOCO/LORO) & \full & 8/11 & 12/12 & 8/11 (27/37\%) \\
D.\,Deterministic: static manifest only & \full & 3 & 5 & 3 (10\%) \\
D.\,Deterministic: wire monitor only & \full & 8 & 8 & 8 (27\%) \\
\addlinespace[1.5pt]
\textbf{E.\,Full policy monitor (wire + PEP 578)} & \full & \textbf{12} & \textbf{12} & \textbf{12 (40\%)} \\
\bottomrule
\end{tabular*}
\caption{\textbf{Mechanism and fairness ablation (Groups A--E) on 30 quiet CVEs} over identical captures at zero FP ($\ge 2/3$ rounds). \emph{Dec.\,(12)} / \emph{Comp.}: global and per-component hits on 12 decoded CVEs; \emph{All 30}: global hits on all 30 quiet CVEs (ML: best of LR, RF, GBM; Group~C hits 12/12 live).}
\label{tab:ablation}
\end{table}

\begin{table*}[t]
\centering
\scriptsize
\setlength{\tabcolsep}{3.5pt}
\renewcommand{\arraystretch}{0.89}
\begin{tabular*}{\textwidth}{@{\extracolsep{\fill}}llrrrccrr@{}}
\toprule
& & \multicolumn{5}{c}{All windows (120 exploited, 120 blocked)} & \multicolumn{2}{c}{Windows with an answer} \\
\cmidrule(lr){3-7} \cmidrule(lr){8-9}
Family & Method & AC@1 (\%) & Bias (\%) & Lift (pp) & 95\% CI & $P$ & Answered (\%) & AC@1 / bias \\
\midrule
\multicolumn{9}{@{}l}{\textit{Unmodified methods}} \\[0.5pt]
Log heuristic & Error keywords & 11.7 & 12.5 & $-$0.8 & $[-10.8, +9.2]$ & 1.00 & 86 & 13.9 / 14.2 \\
 & Log volume & 15.0 & 15.8 & $-$0.8 & $[-8.3, +5.8]$ & 1.00 & 100 & -- \\
 & Template novelty & 5.0 & 5.0 & $+$0.0 & $[0.0, 0.0]$ & 1.00 & 100 & -- \\
\addlinespace[0.5pt]
Topology graph & PageRank (MicroRCA) & 31.7 & 35.0 & $-$3.3 & $[-13.3, +6.7]$ & 0.64 & 100 & -- \\
\addlinespace[0.5pt]
Metric / causal & BARO & 20.0 & 25.8 & $-$5.8 & $[-15.0, +4.2]$ & 0.32 & 100 & -- \\
 & Multi-modal BARO & 6.7 & 5.0 & $+$1.7 & $[-1.7, +5.0]$ & 0.62 & 64 & 9.9 / 8.3 \\
 & Chronos & 33.3 & 31.7 & $+$1.7 & $[-10.0, +14.2]$ & 0.89 & 100 & -- \\
 & TORAI (causal) & 1.7 & 0.8 & $+$0.8 & $[-1.7, +4.2]$ & 1.00 & 52 & 3.2 / 1.6 \\
\addlinespace[0.5pt]
Single-shot LLM & Single-shot LLM & 9.2 & 14.2 & $-$5.0 & $[-16.7, +6.7]$ & 0.51 & 100 & -- \\
\addlinespace[0.5pt]
Agentic RCA & OpenRCA & 10.8 & 19.2 & $-$8.3 & $[-15.8, -1.7]$ & 0.051 & 93 & 11.7 / 20.5 \\
 & Graph-of-States & 5.8 & 6.7 & $-$0.8 & $[-5.8, +4.2]$ & 1.00 & 59 & 9.7 / 11.6 \\
 & mABC (default) & 31.7 & 38.3 & $-$6.7 & $[-18.3, +5.8]$ & 0.36 & 93 & 34.5 / 40.7 \\
\midrule
\multicolumn{9}{@{}l}{\textit{Hardening the observability surface}} \\[0.5pt]
Trigger client hidden & PageRank (MicroRCA) & 31.7 & 40.0 & $-$8.3 & $[-17.5, -0.8]$ & 0.12 & 100 & -- \\
 & Single-shot LLM & 31.7 & 38.3 & $-$6.7 & $[-19.2, +5.8]$ & 0.39 & 100 & -- \\
 & OpenRCA & 15.0 & 15.8 & $-$0.8 & $[-8.3, +6.7]$ & 1.00 & 95 & 15.8 / 16.5 \\
\addlinespace[0.5pt]
mABC & No chain-of-thought & 31.7 & 25.0 & $+$6.7 & $[-1.7, +15.8]$ & 0.21 & 91 & 34.5 / 27.8 \\
 & \textbf{Hardened (both changes)} & 40.0 & 28.3 & $+$11.7 & $[+0.8, +22.5]$ & 0.058 & 88 & 44.9 / 32.7 \\
 & Hardened + security tools & 38.3 & 38.3 & $+$0.0 & $[-10.0, +10.0]$ & 1.00 & 90 & 43.4 / 41.8 \\
\midrule
\multicolumn{9}{@{}l}{\textit{Hardened mABC, other models}} \\[0.5pt]
 & DeepSeek-V4-Pro & 41.7 & 34.2 & $+$7.5 & $[-2.5, +17.5]$ & 0.22 & 83 & 49.0 / 42.3 \\
 & Doubao-2.1-Turbo & 43.3 & 40.8 & $+$2.5 & $[-9.2, +15.0]$ & 0.79 & 66 & 69.3 / 59.0 \\
 & GLM-5.3-Flash & 44.2 & 41.7 & $+$2.5 & $[-6.7, +11.7]$ & 0.73 & 99.6 & 44.5 / 41.7 \\
\bottomrule
\end{tabular*}
\caption{\textbf{Service-level localization on the base corpus.} Lift = AC@1 $-$ bias; CIs and $P$ over 40 vulnerabilities.}
\label{tab:q4-rca}
\end{table*}

\subsection{Policy Ablation, Fragility, and Transfer}
\label{sec:policy-eval}

\textbf{Mechanism and $P^\ast(c)$ fairness ablation.}
Table~\ref{tab:ablation} isolates $P^\ast(c)$ on identical captures across all
30 quiet CVEs and the 12 decoded by our monitor. Without $P^\ast$, standard
telemetry (Group~A) catches at most 4 of 30 quiet CVEs (3 of 12 decoded).
Supervised ML (Group~B) on 33 decoded HTTP, egress, state-change, and PEP~578
context features reaches 0.86--0.88 LORO AUC on known CVEs yet catches 0 of 12
unseen CVEs under LOCO (0.48--0.58 AUC; 2--3 global LORO, 1--2 live), while
context novelty alone and deterministic rules stripped of $P^\ast$ bounds both
catch 0 of 12 globally.

Group~C gives LR, RF, and GBM the same $P^\ast$ signals alongside the 33
context features. Ten separate per-rule columns lift LORO AUC to 0.99 (11 of 12
per-component) yet stay at 0 of 12 under LOCO because disjoint rule violations
rarely co-occur across CVEs. Aggregating into one unified $P^\ast(c)$ mismatch
count lifts ML to 11 of 12 two-class LORO (12 of 12 three-class, 1.00 AUC), 12
of 12 per-component, 12 of 12 frozen live (RF, zero FP), and 8 of 12 unseen
CVEs (GBM LOCO, 0.985 AUC), proving $P^\ast(c)$ drives generalization.
Groups~D and E split deterministic layers: static manifests catch 3 of 30 (6
blocked FPs on dynamic endpoints), stateful wire tracking clears all FPs to
reach 8 of 17 wire CVEs, and four Python hooks reach 12 of 23 server-visible
quiet CVEs (59/59 runs) at zero FP across all 27 products, 253 blocked runs,
216 fault runs (95\% Clopper-Pearson UB $\le 0.64\%$ per run), and 86{,}019
benign base transactions (spanning 29{,}066 auth writes, 9{,}633 declared
calls, and 6{,}327 PEP~578 checks over 3.71\,M events). Wire invariants reuse
unchanged across products (Dify and Onyx secrets; LobeHub and LibreChat egress;
Onyx and APISIX auth).

\begin{figure}[tb]
  \centering
  \includegraphics[width=\columnwidth]{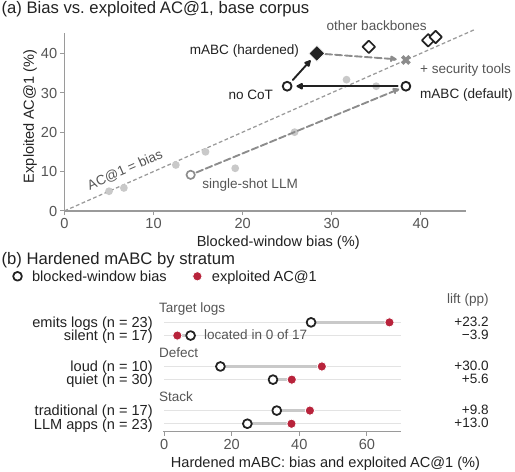}
  \caption{\textbf{Hardening RCA observability.} (a)~Blocked-run bias vs.\
  exploited AC@1. (b)~Hardened mABC by stratum.}
  \label{fig:q4-hardening}
\end{figure}

\begin{figure*}[t]
  \centering
  \includegraphics[width=\textwidth]{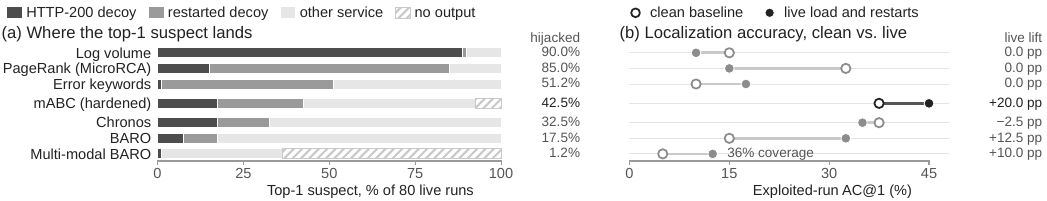}
  \caption{\textbf{RCA under live load and benign neighbor restarts.} (a)~Top
  suspect share. (b)~Exploited AC@1, clean vs.\ live.}
  \label{fig:q4-live-decoys}
\end{figure*}

\textbf{Policy fragility and unseen transfer ($n{=}7$).}
Perturbing only $P^\ast$ inside the frozen wire engine across 698 Atrium runs
measures policy sensitivity. An empty permissive policy catches 0 of 8 wire
CVEs, and coarse infrastructure-only rules drop to 5 of 8 at zero FP (1 of 3
unseen). Deleting 25\% or 50\% of declared egress edges (five seeds) raises
blocked FPR to 1.5\% and 6.0\% (up to 7.0\% on faults), and permuted policies
yield 9.5\% blocked FPR. Static-only rules miss dynamic endpoints (2.5\% base,
8.3\% fault FPR, 2 of 7 unseen), dynamic-only rules lose static anchoring
(10.0\% base FPR), and stripping allowlists hits 17.5\% base, 30.0\% live, and
100\% fault FPR.

Freezing all 860\,LOC by SHA-256 before execution, we tested seven unseen AI
products outside Atrium across 42 differential runs (255 benign transactions)
with default-deny manifests and zero product code. Passive wire monitoring
catches 3 of 3 wire-visible CVEs (9/9 rounds, zero FP): bootstrapped auth
catches Flowise (CVE-2025-26319), and declared egress catches
LangChain-Community SSRF (CVE-2025-2828) and BentoML pickle callback
(CVE-2025-27520). Conversely, Python hooks catch 0 of 4 local CVEs: file reads
in Chainlit (CVE-2026-22218), Gradio (CVE-2024-1561), and LangChain
\texttt{LocalFileStore} (CVE-2024-3571), plus a zero-syscall escape in
smolagents (CVE-2025-5120, \texttt{functools.partial(getattr,
warnings)}).

\textbf{Live load, overhead, and boundary tradeoff.}
Across 64 live-load pairs (120\,s HTTP-200 load and a neighbor restart), the
monitor flags 36/36 exploits, 0/64 blocked runs, and 0/116{,}384 benign
transactions (202{,}403 combined), alerting in 0.43\,s median latency (0.54\,s
p90, zero FP) on 24 live bridges. Wire monitoring reaches 32{,}000\,tx/s per
core with zero request-path latency, emitting 46\,KB of alerts across 6.3\,GB
of traffic (156\,B/request for full context), while PEP~578 adds 0.7--3.5\%
median latency ($\le 3.8\%$ tail, $\le 5.3\%$ throughput drop over
$3{\times}3{,}000$ requests on Langflow and Open WebUI). Across all 30 quiet
CVEs (Table~\ref{tab:policies}), wire checks transfer cleanly yet miss 9 of 17
unparsed protocol or internal ACL cases, PEP~578 hooks fragment (4 of 6 Atrium,
0 of 4 unseen), and 7 of 30 sit off-server or cross-request.

\finding{4}{External monitoring splits by boundary: wire checks transfer
zero-shot at line rate (8 of 17 Atrium, 3 of 3 unseen, 32k\,tx/s, 46\,KB alerts
per 6.3\,GB), whereas PEP~578 hooks fragment (4 of 6, 0 of 4 unseen). Adding
$P^\ast(c)$ lifts semantic ML from 0 to 8 of 12 unseen CVEs (12 of 12 live).}

\section{RCA Follows Topology Priors and Decoys}
\label{sec:rca}

Operators next localize the culprit (18 services for n8n); we score 12 RCA
methods by lift.

\begin{figure*}[t]
  \centering
  \includegraphics[width=\textwidth]{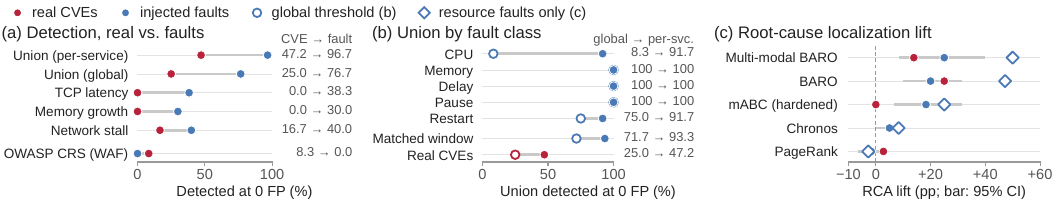}
  \caption{\textbf{Injected faults vs.\ real CVEs on the same 12 stacks.}
  (a, b)~Zero-FP detection. (c)~Localization lift.}
  \label{fig:chaos-control}
\end{figure*}

\subsection{Topology Drives Unmodified RCA}
\label{sec:rca-priors}

Table~\ref{tab:q4-rca} shows why raw AC@1 misleads: PageRank (31.7\%), Chronos
(33.3\%), and default mABC (31.7\%) blame the target just as often on blocked
runs. No unmodified method achieves positive lift ($-8.3$ to $+1.7$\,pp,
$P \ge 0.051$), nor do six single-shot LLMs (8.3--11.7\% AC@1, 12.5--15.8\%
bias). Decomposing retrieval from reranking explains why: BARO and Chronos
retrieve the culprit in top-15 on 98--99\% of windows yet rerank it first on
only 53--56\% of top-5 sets, whereas graph hubs drop silent targets early
(47.6\% top-5) and multimodal BARO abstains on 36\% of windows (63.6\% rerank,
22.7\% top-5). Rewiring 28 of 47 Compose edges (degree-preserving, three seeds,
fixed telemetry) leaves graph-free methods identical while migrating PageRank's
top blocked suspect from \texttt{otel-collector} (61/120) to
\texttt{integration} (43, 61/120) and \texttt{keycloak} (32, 18/120). In mABC,
original edges lead the agent to blame upstream \texttt{rabbitmq} CPU bursts
(200--750\%) on Ollama and Grafana and \texttt{integration} probe traffic on
Keycloak's 17.6\,GiB bomb; severing those edges cuts broker blame (37 to
26--30/120), flipping 16 windows in seed~1 and raising AC@1 ($+12.1$, $+6.7$,
$+8.3$\,pp; $P{=}0.007, 0.22, 0.047$).

\subsection{Hardening Under Live Operational Load}
\label{sec:rca-realism}

Curating RCA inputs outperforms scaling models
(Figure~\ref{fig:q4-hardening}a). Error keywords and single-shot LLMs rank the
\texttt{integration} probe client first in 84/120 and 70/120 exploited runs
(90/120 and 79/120 blocked) despite zero ground-truth membership. Hiding
\texttt{integration} raises single-shot LLM AC@1 by $+22.5$\,pp
($P{=}1.2{\times}10^{-4}$), yet bias rises equally (lift $-6.7$\,pp). In mABC,
hiding \texttt{integration} and disabling speculative chain-of-thought stops
benign neighbor spikes from becoming root causes, raising AC@1 by $+18.3$\,pp
over default mABC ($P{=}0.019$; product-clustered $n{=}27$: $+14.8$\,pp,
$P{=}0.040$) to 40.0\% AC@1 against 28.3\% bias ($+11.7$\,pp lift, CI
$[+0.8, +22.5]$, sign-flip $P{=}0.058$, $+17.3$\,pp on consecutive patches).
Three alternative models reach 41.7--44.2\% AC@1 only by inflating bias
($P \ge 0.22$), and feeding Suricata, OWASP CRS, and SigmaHQ alerts resets lift
to zero (38.3\% each). Hardened mABC reaches 66.7\% AC@1 ($+23.2$\,pp) on
log-emitting targets vs.\ 0 of 17 silent CVEs in $\ge 2$ rounds (3.9\% of
windows, Figure~\ref{fig:q4-hardening}b). Under live load
(Figure~\ref{fig:q4-live-decoys}), HTTP~200 traffic pulls log volume to
\texttt{otel-collector} in 71/80 runs (88.8\%), and benign restarts pull
PageRank to \texttt{grafana} in 58/80 runs (70.0\% hijack, 85.0\% total decoy)
and error keywords in 50.0\%, cutting PageRank from 32.5\% to 15.0\% at zero
lift. Metric-based BARO resists HTTP~200 chatter (17.5\% decoy, $+12.5$\,pp
lift, $P{=}0.23$), hardened mABC reaches 45.0\% AC@1 ($+20.0$\,pp lift,
$P{=}0.057$, 7.5\% unanswered), and multimodal BARO's 1.2\% reflects 64\%
unanswered windows.

\finding{5}{Unmodified RCA reports topology priors and follows operational
decoys. Curating agent inputs yields the sole positive lift and holds under
live load, outperforming larger models and security alerts.}

\section{Injected Faults on the Same Stacks}
\label{sec:faults}

To confirm that our pipeline catches loud disruptions, we inject five standard
faults~\cite{aiopslab,rcaeval} across 12 stacks (6 LLM, 6 infra): CPU loops
(1$\times$, 2$\times$, 4$\times$), 384\,MiB memory hog, 50/200/800\,ms delay,
pause, and restart (216 fault/sham runs plus 72 matched CVE reruns after 60\,s
warmup at 1\,Hz). Figure~\ref{fig:chaos-control}a shows a warm-baseline union
(logs, metrics, packets, per-container z-scores, TCP latency, stalls) catches
76.7\% of faults globally and 96.7\% per service, vs.\ 25.0\% and 47.2\% on
matched CVEs ($P{=}0.013, 0.0039$, $n{=}12$). TCP latency (38.3\% vs.\ 0\%) and
memory (30.0\% vs.\ 0\%, $P{=}0.0005$) fire only on faults, while OWASP CRS
fires only on attacks (8.3\% vs.\ 0\%). Physical faults also persist: CPU and
memory deform metrics in 100\% of runs (4.2\,s onset) and delay or pause
trigger stalls in 91.7--100\% (0.4--0.7\,s), all with 100\% persistence,
whereas CVEs perturb workload signals in 8.3\% with 0.0\% persistence.

Detection scales with CPU dose (83.3\%, 91.7\%, 100\%) and holds under matched
short windows (93.3\%) and equal negative pools ($+51.1$\,pp, $P{=}0.0039$).
Per-service calibration isolates bursty RabbitMQ CPU spikes ($z \approx 160$)
that mask target hogs ($z \approx 40$) globally, lifting CPU detection from
8.3\% to 91.7\% (Figure~\ref{fig:chaos-control}b). Multimodal BARO, BARO, and
hardened mABC localize resource faults with $+50.0$, $+47.2$, and $+25.0$\,pp
lift ($+18.3$ to $+25.0$\,pp across all five classes, $P \le 0.039$,
Figure~\ref{fig:chaos-control}c), while PageRank stays flat ($-1.7$\,pp). The
pipeline catches loud faults while missing quiet decisions.

\section{Implications and Limitations}
\label{sec:discussion}

\textbf{Design principles for decision-plane observability.}
Three architectural changes follow. First, \emph{instrument resource sinks and
check intended policy externally}. Because 30 of 40 CVEs (24 of 30 quiet) lack
checks or bounds, check-site logging has no guard to record. Passive wire
monitors~\cite{deepflow} cover HTTP and egress boundaries immediately (8 of 17
Atrium, 3 of 3 unseen, 32k\,tx/s/core, 46\,KB alerts per 6.3\,GB), whereas
PEP~578 hooks~\cite{pep578} break across frameworks (0 of 4 unseen).

To close all 11 remaining server-visible quiet CVEs ($12/23 \to 23/23$) portably,
frameworks should emit OpenTelemetry spans carrying $(p, a, o)$ to external
$P^\ast(c)$ engines~\cite{resin,blockaid,cedar} across \emph{four resource-sink
primitives}: (1)~tenant, object, and room access (5: RAGFlow, OpenSearch DLS,
Langflow upload, Open WebUI $\times 2$); (2)~secret and auth-header dispatch
(3: LibreChat OIDC, RabbitMQ cookie, APISIX forward-auth); (3)~API auth and
registration quotas (2: PraisonAI, n8n DCR); and (4)~document/tool parser
execution (1: ERPNext XML). Seven of 30 quiet CVEs need cross-request or
client/build checks.

Second, \emph{evaluate and calibrate via blocked controls,
minimal patches, and per-service unions} to isolate release drift and bursty
brokers while preserving rare single-modality spikes.

Third, \emph{curate RCA inputs}, as filtering probe clients, disabling CoT, and excluding syntax alerts
beat larger models.

\textbf{Scope and limitations.} PoCs test application and agent logic without
live token generation on single-host Compose stacks; multi-node clusters
preserve the same request planes. Extending native sink spans to binary
protocols and scaling declarative policies~\cite{cedar} remain open
directions.

\textbf{Ethics.} All 47 CVEs are upstream-disclosed and patched (no zero-days).
Runs use isolated containers, synthetic data, and self-owned sinks without
memory corruption.

\section{Related Work}
\label{sec:related}

\textbf{Observability and AIOps benchmarks.} Tracing~\cite{dapper,deepflow,hindsight}
reveals request paths. Loghub~\cite{loghub} and \mbox{Loghub-2.0}~\cite{jiang-issta24}
curate system logs.
DeathStarBench~\cite{deathstarbench}, TrainTicket~\cite{trainticket},
Nezha~\cite{yu-fse23}, AIOpsLab~\cite{aiopslab}, RCAEval~\cite{rcaeval}, and
ITBench~\cite{itbench} inject faults. \sys{} pairs exploited and blocked
runs of real AI-stack vulnerabilities.

\textbf{Anomaly detection and RCA.} Log detectors span statistical
mining~\cite{xu-pca,iforest} and Drain~\cite{drain} to neural and LLM
models~\cite{deeplog,loganomaly,logrobust,logbert,logprompt,lograg,le-icse22},
while metric and multi-modal models apply Transformers, foundation models, and
fusion~\cite{anomalytransformer,tranad,chronos,sigllm,eadro,hades}. Service RCA
spans topology graphs~\cite{microrca}, causal
inference~\cite{sage-asplos21,rcd,baro,torai}, and LLM
agents~\cite{rcacopilot,roy-fse24,mabc,openrca,gos}; quiet exploits break
perturbation models.

\textbf{Security monitoring, provenance, and AI security.} Prior studies
analyze ML IDS pitfalls~\cite{sommer-sp10}, attack corpora~\cite{cicids}, and
OS provenance~\cite{holmes,nodoze,kairos,magic-sec24} below Python/Node checks.
Alert verification~\cite{kruegel-dimva04} probes host state post-hoc, whereas
30 of 40 missing checks leave hosts intact. Prompt
injection~\cite{greshake-aisec23,injecagent,agentdojo}, offensive CVE
benchmarks~\cite{cvebench,cybench,bountybench}, and
sandboxes~\cite{isolategpt,camel} study model inputs and isolation; \sys{}
evaluates target-side cloud observability and RCA.

\textbf{Policy checking and failure studies.} Specification
monitoring~\cite{ko-sp97} checks intent, runtime systems enforce policies in
modified apps or proxies~\cite{resin,hails,blockaid,cedar}, and static tools
locate missing checks~\cite{near-icse16}. Section~\ref{sec:policy} maps
external recoverability across wire and PEP~578 hooks~\cite{pep578},
quantifying policy fragility and unseen-product transfer.
Outage~\cite{yuan-osdi14,gunawi-socc14}, gray~\cite{grayfailure,lou-nsdi20},
silent~\cite{hochschild-hotos21}, and metastable~\cite{metastable} studies
shaped reliability; quiet exploits need decision-plane
monitoring.

\section{Conclusion}
\label{sec:conclusion}

Cloud observability catches 76.7\% of injected faults (96.7\% per service), yet
real AI-stack CVEs succeed quietly as valid requests. Evaluating 19 detectors,
outcome-aware ML baselines, minimal-patch controls, and 12 RCA methods on
Atrium and \sys{} (27 products, 40 CVEs, 410 runs) shows that standard
telemetry tracks request syntax and resource impact while omitting security
decisions (30 of 40 lack checks or bounds). External policy monitoring
separates 12 of 30 quiet CVEs on Atrium and transfers unchanged to all 3
wire-visible CVEs across 7 unseen AI products at zero~FP, motivating four
resource-sink span primitives paired with external policy engines.

\AddToHook{cmd/thebibliography/after}{%
  \setlength{\itemsep}{2pt plus 1pt minus 0.5pt}}
\bibliographystyle{plain}
\bibliography{references}

@article{dapper,
  title={Dapper, a large-scale distributed systems tracing infrastructure},
  author={Sigelman, Benjamin H and Barroso, Luiz Andr{\'e} and Burrows, Mike and Stephenson, Pat and Plakal, Manoj and Beaver, Donald and Jaspan, Saul and Shanbhag, Chandan},
  year={2010},
  publisher={Technical report, Google, Inc, Mountain View, CA}
}

@inproceedings{hindsight,
  title={The benefit of hindsight: Tracing $\{$Edge-Cases$\}$ in distributed systems},
  author={Zhang, Lei and Xie, Zhiqiang and Anand, Vaastav and Vigfusson, Ymir and Mace, Jonathan},
  booktitle={20th USENIX Symposium on Networked Systems Design and Implementation (NSDI 23)},
  pages={321--339},
  year={2023}
}

@inproceedings{deepflow,
  title={Network-centric distributed tracing with deepflow: Troubleshooting your microservices in zero code},
  author={Shen, Junxian and Zhang, Han and Xiang, Yang and Shi, Xingang and Li, Xinrui and Shen, Yunxi and Zhang, Zijian and Wu, Yongxiang and Yin, Xia and Wang, Jilong and others},
  booktitle={Proceedings of the ACM SIGCOMM 2023 Conference},
  pages={420--437},
  year={2023}
}

@inproceedings{loghub,
  title={Loghub: A large collection of system log datasets for ai-driven log analytics},
  author={Zhu, Jieming and He, Shilin and He, Pinjia and Liu, Jinyang and Lyu, Michael R},
  booktitle={2023 IEEE 34th international symposium on software reliability engineering (ISSRE)},
  pages={355--366},
  year={2023},
  organization={IEEE}
}

@inproceedings{jiang-issta24,
  title={A large-scale evaluation for log parsing techniques: How far are we?},
  author={Jiang, Zhihan and Liu, Jinyang and Huang, Junjie and Li, Yichen and Huo, Yintong and Gu, Jiazhen and Chen, Zhuangbin and Zhu, Jieming and Lyu, Michael R},
  booktitle={Proceedings of the 33rd ACM SIGSOFT international symposium on software testing and analysis},
  pages={223--234},
  year={2024}
}

@inproceedings{deathstarbench,
  title={An open-source benchmark suite for microservices and their hardware-software implications for cloud \& edge systems},
  author={Gan, Yu and Zhang, Yanqi and Cheng, Dailun and Shetty, Ankitha and Rathi, Priyal and Katarki, Nayan and Bruno, Ariana and Hu, Justin and Ritchken, Brian and Jackson, Brendon and others},
  booktitle={Proceedings of the twenty-fourth international conference on architectural support for programming languages and operating systems},
  pages={3--18},
  year={2019}
}

@article{trainticket,
  title={Fault analysis and debugging of microservice systems: Industrial survey, benchmark system, and empirical study},
  author={Zhou, Xiang and Peng, Xin and Xie, Tao and Sun, Jun and Ji, Chao and Li, Wenhai and Ding, Dan},
  journal={IEEE Transactions on Software Engineering},
  volume={47},
  number={2},
  pages={243--260},
  year={2018},
  publisher={IEEE}
}

@inproceedings{yu-fse23,
  title={Nezha: Interpretable fine-grained root causes analysis for microservices on multi-modal observability data},
  author={Yu, Guangba and Chen, Pengfei and Li, Yufeng and Chen, Hongyang and Li, Xiaoyun and Zheng, Zibin},
  booktitle={Proceedings of the 31st ACM joint European software engineering conference and symposium on the foundations of software engineering},
  pages={553--565},
  year={2023}
}

@article{aiopslab,
  title={Aiopslab: A holistic framework to evaluate ai agents for enabling autonomous clouds},
  author={Chen, Yinfang and Shetty, Manish and Somashekar, Gagan and Ma, Minghua and Simmhan, Yogesh and Mace, Jonathan and Bansal, Chetan and Wang, Rujia and Rajmohan, Saravan},
  journal={Proceedings of Machine Learning and Systems},
  volume={7},
  year={2025}
}

@inproceedings{rcaeval,
  title={Rcaeval: A benchmark for root cause analysis of microservice systems with telemetry data},
  author={Pham, Luan and Zhang, Hongyu and Ha, Huong and Salim, Flora and Zhang, Xiuzhen},
  booktitle={Companion Proceedings of the ACM on Web Conference 2025},
  pages={777--780},
  year={2025}
}

@article{itbench,
  title={ITBench: Evaluating AI agents across diverse real-world IT automation tasks},
  author={Jha, Saurabh and Arora, Rohan and Watanabe, Yuji and Yanagawa, Takumi and Chen, Yinfang and Clark, Jackson and Bhavya, Bhavya and Verma, Mudit and Kumar, Harshit and Kitahara, Hirokuni and others},
  journal={arXiv preprint arXiv:2502.05352},
  year={2025}
}

@inproceedings{iforest,
  title={Isolation forest},
  author={Liu, Fei Tony and Ting, Kai Ming and Zhou, Zhi-Hua},
  booktitle={2008 eighth ieee international conference on data mining},
  pages={413--422},
  year={2008},
  organization={Ieee}
}

@inproceedings{xu-pca,
  title={Detecting large-scale system problems by mining console logs},
  author={Xu, Wei and Huang, Ling and Fox, Armando and Patterson, David and Jordan, Michael I},
  booktitle={Proceedings of the ACM SIGOPS 22nd symposium on Operating systems principles},
  pages={117--132},
  year={2009}
}

@inproceedings{drain,
  title={Drain: An online log parsing approach with fixed depth tree},
  author={He, Pinjia and Zhu, Jieming and Zheng, Zibin and Lyu, Michael R},
  booktitle={2017 IEEE international conference on web services (ICWS)},
  pages={33--40},
  year={2017},
  organization={IEEE}
}

@inproceedings{deeplog,
  title={Deeplog: Anomaly detection and diagnosis from system logs through deep learning},
  author={Du, Min and Li, Feifei and Zheng, Guineng and Srikumar, Vivek},
  booktitle={Proceedings of the 2017 ACM SIGSAC conference on computer and communications security},
  pages={1285--1298},
  year={2017}
}

@inproceedings{loganomaly,
  title={Loganomaly: Unsupervised detection of sequential and quantitative anomalies in unstructured logs.},
  author={Meng, Weibin and Liu, Ying and Zhu, Yichen and Zhang, Shenglin and Pei, Dan and Liu, Yuqing and Chen, Yihao and Zhang, Ruizhi and Tao, Shimin and Sun, Pei and others},
  booktitle={Ijcai},
  volume={19},
  number={7},
  pages={4739--4745},
  year={2019}
}

@inproceedings{logrobust,
  title={Robust log-based anomaly detection on unstable log data},
  author={Zhang, Xu and Xu, Yong and Lin, Qingwei and Qiao, Bo and Zhang, Hongyu and Dang, Yingnong and Xie, Chunyu and Yang, Xinsheng and Cheng, Qian and Li, Ze and others},
  booktitle={Proceedings of the 2019 27th ACM joint meeting on European software engineering conference and symposium on the foundations of software engineering},
  pages={807--817},
  year={2019}
}

@inproceedings{logbert,
  title={Logbert: Log anomaly detection via bert},
  author={Guo, Haixuan and Yuan, Shuhan and Wu, Xintao},
  booktitle={2021 international joint conference on neural networks (IJCNN)},
  pages={1--8},
  year={2021},
  organization={IEEE}
}

@inproceedings{le-icse22,
  title={Log-based anomaly detection with deep learning: How far are we?},
  author={Le, Van-Hoang and Zhang, Hongyu},
  booktitle={Proceedings of the 44th international conference on software engineering},
  pages={1356--1367},
  year={2022}
}

@article{anomalytransformer,
  title={Anomaly transformer: Time series anomaly detection with association discrepancy},
  author={Xu, Jiehui and Wu, Haixu and Wang, Jianmin and Long, Mingsheng},
  journal={arXiv preprint arXiv:2110.02642},
  year={2021}
}

@article{tranad,
  title={Tranad: Deep transformer networks for anomaly detection in multivariate time series data},
  author={Tuli, Shreshth and Casale, Giuliano and Jennings, Nicholas R},
  journal={arXiv preprint arXiv:2201.07284},
  year={2022}
}

@inproceedings{eadro,
  title={Eadro: An end-to-end troubleshooting framework for microservices on multi-source data},
  author={Lee, Cheryl and Yang, Tianyi and Chen, Zhuangbin and Su, Yuxin and Lyu, Michael R},
  booktitle={2023 IEEE/ACM 45th International Conference on Software Engineering (ICSE)},
  pages={1750--1762},
  year={2023},
  organization={IEEE}
}

@inproceedings{hades,
  title={Heterogeneous anomaly detection for software systems via semi-supervised cross-modal attention},
  author={Lee, Cheryl and Yang, Tianyi and Chen, Zhuangbin and Su, Yuxin and Yang, Yongqiang and Lyu, Michael R},
  booktitle={2023 IEEE/ACM 45th International Conference on Software Engineering (ICSE)},
  pages={1724--1736},
  year={2023},
  organization={IEEE}
}

@article{chronos,
  title={Chronos: Learning the language of time series},
  author={Ansari, Abdul Fatir and Stella, Lorenzo and Turkmen, Caner and Zhang, Xiyuan and Mercado, Pedro and Shen, Huibin and Shchur, Oleksandr and Rangapuram, Syama Sundar and Arango, Sebastian Pineda and Kapoor, Shubham and others},
  journal={arXiv preprint arXiv:2403.07815},
  year={2024}
}

@article{sigllm,
  title={Large language models can be zero-shot anomaly detectors for time series?},
  author={Alnegheimish, Sarah and Nguyen, Linh and Berti-Equille, Laure and Veeramachaneni, Kalyan},
  journal={arXiv preprint arXiv:2405.14755},
  year={2024}
}

@inproceedings{logprompt,
  title={Logprompt: Prompt engineering towards zero-shot and interpretable log analysis},
  author={Liu, Yilun and Tao, Shimin and Meng, Weibin and Yao, Feiyu and Zhao, Xiaofeng and Yang, Hao},
  booktitle={Proceedings of the 2024 IEEE/ACM 46th international conference on software engineering: Companion proceedings},
  pages={364--365},
  year={2024}
}

@inproceedings{lograg,
  title={Lograg: Semi-supervised log-based anomaly detection with retrieval-augmented generation},
  author={Zhang, Wanhao and Zhang, Qianli and Yu, Enyu and Ren, Yuxiang and Meng, Yeqing and Qiu, Mingxi and Wang, Jilong},
  booktitle={2024 IEEE international conference on web services (ICWS)},
  pages={1100--1102},
  year={2024},
  organization={IEEE}
}

@inproceedings{microrca,
  title={Microrca: Root cause localization of performance issues in microservices},
  author={Wu, Li and Tordsson, Johan and Elmroth, Erik and Kao, Odej},
  booktitle={IEEE/IFIP Network Operations and Management Symposium (NOMS)},
  year={2020}
}

@inproceedings{sage-asplos21,
  title={Sage: practical and scalable ML-driven performance debugging in microservices},
  author={Gan, Yu and Liang, Mingyu and Dev, Sundar and Lo, David and Delimitrou, Christina},
  booktitle={Proceedings of the 26th ACM international conference on architectural support for programming languages and operating systems},
  pages={135--151},
  year={2021}
}

@article{rcd,
  title={Root cause analysis of failures in microservices through causal discovery},
  author={Ikram, Azam and Chakraborty, Sarthak and Mitra, Subrata and Saini, Shiv and Bagchi, Saurabh and Kocaoglu, Murat},
  journal={Advances in Neural Information Processing Systems},
  volume={35},
  pages={31158--31170},
  year={2022}
}

@article{baro,
  title={Baro: Robust root cause analysis for microservices via multivariate bayesian online change point detection},
  author={Pham, Luan and Ha, Huong and Zhang, Hongyu},
  journal={Proceedings of the ACM on Software Engineering},
  volume={1},
  number={FSE},
  pages={2214--2237},
  year={2024},
  publisher={ACM, New York, NY, USA}
}

@inproceedings{rcacopilot,
  title={Automatic root cause analysis via large language models for cloud incidents},
  author={Chen, Yinfang and Xie, Huaibing and Ma, Minghua and Kang, Yu and Gao, Xin and Shi, Liu and Cao, Yunjie and Gao, Xuedong and Fan, Hao and Wen, Ming and others},
  booktitle={Proceedings of the Nineteenth European Conference on Computer Systems},
  pages={674--688},
  year={2024}
}

@inproceedings{roy-fse24,
  title={Exploring llm-based agents for root cause analysis},
  author={Roy, Devjeet and Zhang, Xuchao and Bhave, Rashi and Bansal, Chetan and Las-Casas, Pedro and Fonseca, Rodrigo and Rajmohan, Saravan},
  booktitle={Companion proceedings of the 32nd ACM international conference on the foundations of software engineering},
  pages={208--219},
  year={2024}
}

@inproceedings{mabc,
  title={mABC: multi-Agent Blockchain-Inspired Collaboration for root cause analysis in micro-services architecture},
  author={Zhang, Wei and Guo, Hongcheng and Yang, Jian and Tian, Zhoujin and Zhang, Yi and Chaoran, Yan and Li, Zhoujun and Li, Tongliang and Shi, Xu and Zheng, Liangfan and others},
  booktitle={Findings of the Association for Computational Linguistics: EMNLP 2024},
  pages={4017--4033},
  year={2024}
}

@inproceedings{openrca,
  title={OpenRCA: Can large language models locate the root cause of software failures?},
  author={Xu, Junjielong and Zhang, Qinan and Zhong, Zhiqing and He, Shilin and Zhang, Chaoyun and Lin, Qingwei and Pei, Dan and He, Pinjia and Zhang, Dongmei and Zhang, Qi},
  booktitle={International Conference on Learning Representations},
  volume={2025},
  pages={84562--84590},
  year={2025}
}

@article{torai,
  title={TORAI: Multi-source Root Cause Analysis for Blind Spots in Microservice Service Call Graph},
  author={Pham, Luan and Ha, Huong and Zhang, Xiuzhen and Zhang, Hongyu},
  journal={Proceedings of the ACM on Software Engineering},
  volume={3},
  number={FSE},
  pages={2928--2951},
  year={2026},
  publisher={ACM, New York, NY, USA}
}

@article{gos,
  title={Graph of States: Solving Abductive Tasks with Large Language Models},
  author={Luo, Yu and Gao, Rongchen and Teng, Lu and Wen, Xidao and Jiang, Jiamin and Zhang, Qingliang and Sun, Yongqian and Zhang, Shenglin and Feng, Jiasong and Liu, Tong and others},
  journal={arXiv preprint arXiv:2603.21250},
  year={2026}
}

@inproceedings{kruegel-dimva04,
  title={Alert verification determining the success of intrusion attempts},
  author={Kruegel, Christopher and Robertson, William},
  booktitle={Detection of intrusions and malware \& vulnerability assessment, GI SIG SIDAR workshop, DIMVA 2004},
  pages={25--38},
  year={2004},
  organization={Gesellschaft f{\"u}r Informatik eV}
}

@inproceedings{sommer-sp10,
  title={Outside the closed world: On using machine learning for network intrusion detection},
  author={Sommer, Robin and Paxson, Vern},
  booktitle={2010 IEEE symposium on security and privacy},
  pages={305--316},
  year={2010},
  organization={IEEE}
}

@article{cicids,
  title={Toward generating a new intrusion detection dataset and intrusion traffic characterization.},
  author={Sharafaldin, Iman and Lashkari, Arash Habibi and Ghorbani, Ali A and others},
  journal={ICISSp},
  volume={1},
  number={2018},
  pages={108--116},
  year={2018}
}

@inproceedings{holmes,
  title={Holmes: real-time apt detection through correlation of suspicious information flows},
  author={Milajerdi, Sadegh M and Gjomemo, Rigel and Eshete, Birhanu and Sekar, Ramachandran and Venkatakrishnan, VN},
  booktitle={2019 IEEE symposium on security and privacy (SP)},
  pages={1137--1152},
  year={2019},
  organization={IEEE}
}

@inproceedings{nodoze,
  title={Nodoze: Combatting threat alert fatigue with automated provenance triage},
  author={Hassan, Wajih Ul and Guo, Shengjian and Li, Ding and Chen, Zhengzhang and Jee, Kangkook and Li, Zhichun and Bates, Adam},
  booktitle={network and distributed systems security symposium},
  year={2019}
}

@inproceedings{kairos,
  title={Kairos: Practical intrusion detection and investigation using whole-system provenance},
  author={Cheng, Zijun and Lv, Qiujian and Liang, Jinyuan and Wang, Yan and Sun, Degang and Pasquier, Thomas and Han, Xueyuan},
  booktitle={2024 IEEE Symposium on Security and Privacy (SP)},
  pages={3533--3551},
  year={2024},
  organization={IEEE}
}

@inproceedings{magic-sec24,
  title={$\{$MAGIC$\}$: Detecting advanced persistent threats via masked graph representation learning},
  author={Jia, Zian and Xiong, Yun and Nan, Yuhong and Zhang, Yao and Zhao, Jinjing and Wen, Mi},
  booktitle={33rd USENIX security symposium (USENIX Security 24)},
  pages={5197--5214},
  year={2024}
}

@inproceedings{ko-sp97,
  title={Execution monitoring of security-critical programs in distributed systems: A specification-based approach},
  author={Ko, Calvin and Ruschitzka, Manfred and Levitt, Karl},
  booktitle={Proceedings. 1997 IEEE symposium on security and privacy (Cat. No. 97CB36097)},
  pages={175--187},
  year={1997},
  organization={IEEE}
}

@inproceedings{resin,
  title={Improving application security with data flow assertions},
  author={Yip, Alexander and Wang, Xi and Zeldovich, Nickolai and Kaashoek, M Frans},
  booktitle={Proceedings of the ACM SIGOPS 22nd symposium on Operating systems principles},
  pages={291--304},
  year={2009}
}

@article{hails,
  title={Hails: Protecting data privacy in untrusted web applications},
  author={Giffin, Daniel and Levy, Amit and Stefan, Deian and Terei, David and Mazi{\`e}res, David and Mitchell, John and Russo, Alejandro},
  journal={Journal of Computer Security},
  volume={25},
  number={4-5},
  pages={427--461},
  year={2017},
  publisher={SAGE Publications, Sage UK: London, England}
}

@inproceedings{near-icse16,
  title={Finding security bugs in web applications using a catalog of access control patterns},
  author={Near, Joseph P and Jackson, Daniel},
  booktitle={Proceedings of the 38th International Conference on Software Engineering},
  pages={947--958},
  year={2016}
}

@misc{pep578,
  author       = {Steve Dower},
  title        = {{PEP} 578: {Python} Runtime Audit Hooks},
  year         = {2018},
  month        = jun,
  howpublished = {\url{https://peps.python.org/pep-0578/}}
}

@inproceedings{blockaid,
  title={Blockaid: Data access policy enforcement for web applications},
  author={Zhang, Wen and Sheng, Eric and Chang, Michael and Panda, Aurojit and Sagiv, Mooly and Shenker, Scott},
  booktitle={16th USENIX Symposium on Operating Systems Design and Implementation (OSDI 22)},
  pages={701--718},
  year={2022}
}

@article{cedar,
  title={Cedar: A new language for expressive, fast, safe, and analyzable authorization},
  author={Cutler, Joseph W and Disselkoen, Craig and Eline, Aaron and He, Shaobo and Headley, Kyle and Hicks, Michael and Hietala, Kesha and Ioannidis, Eleftherios and Kastner, John and Mamat, Anwar and others},
  journal={Proceedings of the ACM on Programming Languages},
  volume={8},
  number={OOPSLA1},
  pages={670--697},
  year={2024},
  publisher={ACM, New York, NY, USA}
}

@inproceedings{greshake-aisec23,
  title={Not what you've signed up for: Compromising real-world llm-integrated applications with indirect prompt injection},
  author={Greshake, Kai and Abdelnabi, Sahar and Mishra, Shailesh and Endres, Christoph and Holz, Thorsten and Fritz, Mario},
  booktitle={Proceedings of the 16th ACM workshop on artificial intelligence and security},
  pages={79--90},
  year={2023}
}

@inproceedings{injecagent,
  title={Injecagent: Benchmarking indirect prompt injections in tool-integrated large language model agents},
  author={Zhan, Qiusi and Liang, Zhixiang and Ying, Zifan and Kang, Daniel},
  booktitle={Findings of the Association for Computational Linguistics: ACL 2024},
  pages={10471--10506},
  year={2024}
}

@article{agentdojo,
  title={Agentdojo: A dynamic environment to evaluate prompt injection attacks and defenses for llm agents},
  author={Debenedetti, Edoardo and Zhang, Jie and Balunovic, Mislav and Beurer-Kellner, Luca and Fischer, Marc and Tram{\`e}r, Florian},
  journal={Advances in neural information processing systems},
  volume={37},
  pages={82895--82920},
  year={2024}
}

@article{isolategpt,
  title={Isolategpt: An execution isolation architecture for llm-based agentic systems},
  author={Wu, Yuhao and Roesner, Franziska and Kohno, Tadayoshi and Zhang, Ning and Iqbal, Umar},
  journal={arXiv preprint arXiv:2403.04960},
  year={2024}
}

@article{cvebench,
  title={CVE-bench: A benchmark for AI agents' ability to exploit real-world web application vulnerabilities},
  author={Zhu, Yuxuan and Kellermann, Antony and Bowman, Dylan and Li, Philip and Gupta, Akul and Danda, Adarsh and Fang, Richard and Jensen, Conner and Ihli, Eric and Benn, Jason and others},
  journal={arXiv preprint arXiv:2503.17332},
  year={2025}
}

@inproceedings{cybench,
  title={Cybench: A framework for evaluating cybersecurity capabilities and risks of language models},
  author={Zhang, Andy K and Perry, Neil and Dulepet, Riya and Ji, Joey and Menders, Celeste and Lin, Justin and Jones, Eliot and Hussein, Gashon and Liu, Samantha and Jasper, Donovan and others},
  booktitle={International Conference on Learning Representations},
  volume={2025},
  pages={25094--25243},
  year={2025}
}

@article{bountybench,
  title={Bountybench: Dollar impact of ai agent attackers and defenders on real-world cybersecurity systems},
  author={Zhang, Andy and Ji, Joey and Menders, Celeste and Dulepet, Riya and Qin, Thomas and Wang, Ron and Wu, Junrong and Liao, Kyleen and Li, Jiliang and Hu, Jinghan and others},
  journal={Advances in Neural Information Processing Systems},
  volume={38},
  year={2026}
}

@inproceedings{camel,
  title={Defeating prompt injections by design},
  author={Debenedetti, Edoardo and Shumailov, Ilia and Fan, Tianqi and Hayes, Jamie and Carlini, Nicholas and Fabian, Daniel and Kern, Christoph and Shi, Chongyang and Terzis, Andreas and Tram{\`e}r, Florian},
  booktitle={2026 IEEE Conference on Secure and Trustworthy Machine Learning (SaTML)},
  pages={587--618},
  year={2026},
  organization={IEEE}
}

@inproceedings{yuan-osdi14,
  title={Simple testing can prevent most critical failures: An analysis of production failures in distributed $\{$Data-Intensive$\}$ systems},
  author={Yuan, Ding and Luo, Yu and Zhuang, Xin and Rodrigues, Guilherme Renna and Zhao, Xu and Zhang, Yongle and Jain, Pranay U and Stumm, Michael},
  booktitle={11th USENIX Symposium on Operating Systems Design and Implementation (OSDI 14)},
  pages={249--265},
  year={2014}
}

@inproceedings{gunawi-socc14,
  title={What bugs live in the cloud? a study of 3000+ issues in cloud systems},
  author={Gunawi, Haryadi S and Hao, Mingzhe and Leesatapornwongsa, Tanakorn and Patana-Anake, Tiratat and Do, Thanh and Adityatama, Jeffry and Eliazar, Kurnia J and Laksono, Agung and Lukman, Jeffrey F and Martin, Vincentius and others},
  booktitle={Proceedings of the ACM symposium on cloud computing},
  pages={1--14},
  year={2014}
}

@inproceedings{grayfailure,
  title={Gray failure: The achilles' heel of cloud-scale systems},
  author={Huang, Peng and Guo, Chuanxiong and Zhou, Lidong and Lorch, Jacob R and Dang, Yingnong and Chintalapati, Murali and Yao, Randolph},
  booktitle={Proceedings of the 16th Workshop on Hot Topics in Operating Systems},
  pages={150--155},
  year={2017}
}

@inproceedings{lou-nsdi20,
  title={Understanding, detecting and localizing partial failures in large system software},
  author={Lou, Chang and Huang, Peng and Smith, Scott},
  booktitle={17th USENIX Symposium on Networked Systems Design and Implementation (NSDI 20)},
  pages={559--574},
  year={2020}
}

@inproceedings{hochschild-hotos21,
  title={Cores that don't count},
  author={Hochschild, Peter H and Turner, Paul and Mogul, Jeffrey C and Govindaraju, Rama and Ranganathan, Parthasarathy and Culler, David E and Vahdat, Amin},
  booktitle={Proceedings of the Workshop on Hot Topics in Operating Systems},
  pages={9--16},
  year={2021}
}

@inproceedings{metastable,
  title={Metastable failures in the wild},
  author={Huang, Lexiang and Magnusson, Matthew and Muralikrishna, Abishek Bangalore and Estyak, Salman and Isaacs, Rebecca and Aghayev, Abutalib and Zhu, Timothy and Charapko, Aleksey},
  booktitle={16th USENIX Symposium on Operating Systems Design and Implementation (OSDI 22)},
  pages={73--90},
  year={2022}
}

\end{document}